\documentclass[aps,twocolumn,superscriptaddress,nofootinbib,a4paper,longbibliography]{revtex4-2}

\usepackage{times}
\usepackage{epsfig}
\usepackage{amsfonts}
\usepackage{amsmath}
\usepackage{amsthm}
\usepackage{amssymb}					
\usepackage{amsthm}
\usepackage{dsfont}
\usepackage{bm}
\usepackage{color}
\usepackage{multirow}
\usepackage[normalem]{ulem}
\newcommand{\stkout}[1]{\ifmmode\text{\sout{\ensuremath{#1}}}\else\sout{#1}\fi}
\usepackage{latexsym}
\usepackage{natbib}
\usepackage{verbatim}
\usepackage[T1]{fontenc}
\usepackage{float}
\usepackage{graphicx}
\usepackage{subcaption}
\usepackage{physics}
\usepackage{soul}
\usepackage{caption}
\usepackage{subcaption}
\usepackage{diagbox}
\usepackage{bbm}
\usepackage{tablefootnote}
\usepackage{adjustbox}
\usepackage[dvipsnames]{xcolor}
\usepackage[font=small,labelfont=bf]{caption}
\usepackage{url}
\usepackage{booktabs}
\usepackage{xspace}

\newtheorem{theorem}{Theorem}
\newtheorem{proposition}[theorem]{Proposition}

\newtheorem{lemma}[theorem]{Lemma}

\newtheorem{result}{Result}

\theoremstyle{definition}

\newcommand{\bracket}[3]{\langle#1|#2|#3\rangle}
\newcommand{\expect}[1]{\langle#1\rangle}

\newcommand{\E}{\mathbb E}
\newcommand{\id}{\mathds{1}}

\usepackage{amssymb}
\usepackage[customcolors]{hf-tikz} 
\usetikzlibrary{patterns}
\usetikzlibrary{matrix,decorations.pathreplacing}

\pgfkeys{tikz/mymatrixenv/.style={decoration={brace},every left delimiter/.style={xshift=8pt},every right delimiter/.style={xshift=-8pt}}}
\pgfkeys{tikz/mymatrix/.style={matrix of math nodes,nodes in empty cells,left delimiter={[},right delimiter={]},inner sep=1pt,outer sep=1.5pt,column sep=2pt,row sep=2pt,nodes={minimum width=20pt,minimum height=10pt,anchor=center,inner sep=0pt,outer sep=0pt}}}
\pgfkeys{tikz/mymatrixbrace/.style={decorate,thick}}

\usepackage[colorlinks=true,linkcolor=blue,citecolor=magenta,urlcolor=blue]{hyperref}

\begin{document}
	

\title{Toward large quantum advantage in the prepare-and-measure experiments}
	
\author{Alexander Bernal}		
\affiliation{Physics Department and NanoLund, Lund University, Box 118, 22100 Lund, Sweden.}
	
\author{Armin Tavakoli}		
\affiliation{Physics Department and NanoLund, Lund University, Box 118, 22100 Lund, Sweden.}

\begin{abstract}
Quantum advantage in the prepare-and-measure scenario stems from the ability of quantum systems to generate correlations that cannot be reproduced classically without using more communication. Here, we introduce witness tests implemented with single $d$-level quantum systems that establish an exponential separation between classical and quantum communication, measured in bits and qubits, at any fixed nonzero visibility and detection efficiency. We report very large separations, certifiable with finite experimental trials, that can be sustained under substantial noise and loss already at quantum dimensions in the lower hundreds. Our results open a route to scalable quantum advantage in black-box communication experiments, where reproducing quantum correlations requires classical message alphabets many orders of magnitude larger than the quantum dimension.	
\end{abstract}	
	
\date{\today}

\maketitle

\textit{Introduction.---} The quantum prepare-and-measure scenario is the simplest and most widely studied setting for comparing quantum and classical communication \cite{Brask2026, Oliveira2026}. It features a sender, Alice, who prepares states, and a receiver, Bob, who measures them. A fundamental motivation for  this scenario is that $d$-dimensional quantum systems can generate correlations  that require classical messages of dimension greater than $d$ to reproduce \cite{Wiesner1983, Ambainis1999}. Such advantages have been demonstrated in many experiments  (see e.g.~Refs~\cite{Spekkens2009, Hendrych2012, Ahrens2012, Tavakoli2015, Martinez2018, Aguilar2018}).

While the existence of quantum advantage is well-known, the question of how large it can be remains open. Demonstrating that a $d$-dimensional quantum system outperforms a classical system of the same dimension is qualitatively different from ruling out classical systems of a dimension  many orders of magnitude larger. 
Certifying such separations with quantum systems of moderate dimension, while accounting for noise, loss and finite statistics, would open up a previously unexplored regime of quantum advantage in prepare-and-measure experiments. Notably, large separations between quantum and classical communication are known from quantum communication complexity \cite{Raz1999, Buhrman2001, Gavinsky2008}, but translating such separations into robust, rigorous and practically viable tests remains a challenge in both theory and experiment (see e.g.~\cite{Kumar2019, Yacoub2026}).

Revisiting the question of how to unlock scalable quantum advantage in communication experiments is timely because recent works have shown that,  under ideal conditions, quantum prepare-and-measure correlations can become unboundedly expensive to  simulate classically \cite{Gois2026, Tavakoli2026, Castellano2026}.  The quantum dimension plays a decisive role in this. If Alice sends qubit states ($d=2$), two bits of classical communication suffice to simulate any quantum correlation \cite{Renner2023}, but in striking contrast, no bounded classical message can  do the same when  $d\geq4$ \cite{Gois2026}. However, this unbounded advantage at fixed dimension is an all-or-nothing phenomenon, as any full-rank noise  removes the singularity (see e.g.~\cite{Svegborn2026}). It therefore remains open how large a quantum advantage can be certified under realistic conditions, taking into account the presence of noise, loss and finite statistics. Bridging this gap between an in-principle unbounded advantage and a very large realistically observable one is the purpose of this work.

How best to approach this challenge? The most immediate and appealing option is to consider the smallest possible dimension, namely $d=4$, and try to approach the singularity. However, we argue that this route is poorly suited to certifying large quantum advantages. Even assuming infinite trials and lossless experiments, our Result~\ref{ResultCostBound} shows that ruling out a very large classical message alphabet, say, one million times larger than the quantum dimension, cannot be achieved with an isotropic visibility below $99.2\%$ — and the true requirement is likely far more demanding. Consequently, we turn to larger dimensions. However, we find that approaching the singularity encounters a further obstruction independent of $d$. In Result~\ref{ResultLinWitness}, we show that no single linear witness, even under ideal conditions, can detect the singularity. This limitation is significant because linear witnesses are  standard  for analysing prepare-and-measure correlations and underpin most proposals for practical tests \cite{Brask2026,Oliveira2026}. Therefore,  we  follow a different route: increasing the quantum dimension to certify finite but very large and robust separations using linear witnesses.

To this end, we introduce a prepare-and-measure task for which the classical message dimension certified by the quantum correlations grows superpolynomially with $d$. If counted instead in the number of qubits versus number of bits, the separation grows exponentially. In practice,  large separations emerge already at dimensions in the high double digits under the fair-sampling assumption, and in the lower  hundreds when substantial losses are also taken into account. Through an analysis of finitely statistics, we show that these separations can be certified with a reasonable number of experimental trials  while guaranteeing  adequate statistical confidence. 

Our test is conceptually simple. In each trial, Alice prepares a random pure state and Bob measures it in an independently chosen random orthonormal basis. The overlap between the prepared state and the basis vector associated with Bob's outcome determines the score of the trial. From the accumulated scores, we can rigorously exclude all classical protocols up to a given message dimension, while allowing unlimited shared randomness, unrestricted local computation and memory between trials. To exemplify the magnitude of the advantage, we find that a quantum dimension of $d=321$, an isotropic visibility of $75\%$, a detection efficiency of $10\%$ and $50\,000$ randomised trials suffice to certify a billion-fold communication advantage with at least $95\%$ probability at a significance level of $1\%$. Under the fair-sampling assumption, the required dimension falls to $d=188$, with all parameters unchanged.


\textit{Classical cost in prepare-and-measure scenarios.---}
Alice and Bob receive independent inputs $x$ and $y$ respectively. Alice encodes $x$ into a quantum state  $\rho_x$ with Hilbert space dimension $d$. The state is sent to Bob who applies a measurement $\{M_{b|y}\}_b$ with outcome  $b$. The probabilities describing the input-output experiment are given by Born's rule, namely
\begin{equation}
	p_Q(b|x,y) = \tr\left(\rho_x M_{b|y}\right).
\end{equation}

In contrast, a classical model of the prepare-and-measure scenario lets Alice and Bob share a classical random variable, $\lambda$, with some probability density $p(\lambda)$. Alice uses a probabilistic encoding  $p_A(c|x,\lambda)$ to choose a classical message $c$, and Bob similarly decodes it  to his outcome via a probabilistic response $p_B(b|y,c,\lambda)$. The classical correlations become
\begin{equation}
	p_C(b|x,y)=\int d\lambda \,p(\lambda) \sum_{c=1}^m p_A(c|x,\lambda)p_B(b|c,y,\lambda),
\end{equation}
where $m$ is the size of the message's alphabet. We can therefore define the classical cost of simulating a given quantum distribution $p_Q$ as the smallest necessary $m$, namely
\begin{equation}
	\mathcal{C}[p_Q] = \min\{m: \quad \exists p_C \quad \text{s.t} \quad p_C=p_Q\}.
\end{equation}

Ref~\cite{Gois2026} has shown that there exists a $p_Q$ with $\mathcal{C}[p_Q]=\infty$ if and only if $d\geq 4$. We give an alternative proof of this unbounded classical cost in End Matter part~\ref{EMCarlos}, based on one technical lemma proved in Appendix~\ref{AppProofLemma}.

\textit{Limitations of approaching the singularity.---} Linear witnesses are the standard tool for constructing experimentally testable criteria for correlations.  They are sufficient to separate points from closed convex sets and are usually much easier to analyse than nonlinear alternatives. In prepare-and-measure scenarios they take the form
\begin{equation}\label{linearwitness}
W_\mathrm{lin} = \int dx\, dy\, \sum_b w_{bxy} p(b|x,y), 
\end{equation}
where $w_{bxy}$ are real weights interpreted as the pay-off associated with the tuple $(b,x,y)$. However, we find that these witnesses have an inherent limitation.

\begin{result}\label{ResultLinWitness}
	No linear witness, as defined in Eq~\eqref{linearwitness},  can certify an unbounded classical cost for any quantum correlation.
\end{result}
\begin{proof}
	The proof is given in End Matter part \ref{EMLinWitess} and relies on the observation that any would-be successful linear witness must be restricted to a highly constrained form. This form requires that for given $(x,y)$ some outcomes are forbidden. The classical model needs not to reproduce $p_Q$ but only to avoid outputting the forbidden outcomes. We prove that this simpler task is solvable with a finite classical alphabet.
\end{proof}

An infinite family of linear witnesses can nevertheless reveal the singularity (used in End Matter part \ref{EMCarlos}), and nonlinear witnesses offer another possible route. However, detecting the singularity under ideal conditions tells us little about how much quantum advantage can still be certified in the presence of imperfections. Our next result bounds the classical cost whenever the preparations are subject to any form of full-rank noise, thereby limiting what any witness can certify.

\begin{result}[Bound on classical cost]\label{ResultCostBound}
	Suppose   $\exists\, \delta>0$ such that the states satisfy  $\rho_x\succeq \delta \mathds{1}$. Every quantum correlation obtained by measuring these states has a cost bounded by 
	\begin{equation}
	\mathcal{C}(\delta) \leq \left(\frac{1}{\delta(d-1)}\right)^{d-1}.
	\end{equation} 
\end{result}
\begin{proof}
The proof is given in End Matter part \ref{EMCostBound}. It is based on an explicit classical model in which shared randomness is used to distribute a list of $m$ Haar-random pure states and Alice checks which one of them is closest to her input state $\rho_x$. She sends the label of that state to Bob who samples his output from the Born-rule distribution obtained from the  approximation state  and his would-be POVM. Haar symmetry makes the approximation error isotropic. With sufficiently many messages, this error can be compensated by adjusting the states being approximated, yielding an exact simulation.
\end{proof}

Result~\ref{ResultCostBound} is most likely not close to being  tight for $d\geq 4$ (as argued in Appendix~\ref{AppNoSR}), but it already establishes stringent noise requirements for certifying large quantum advantages in small dimensions. For instance, in $d=4$, a million-fold advantage requires an isotropic visibility exceeding approximately $99.2\%$, irrespective of the witness employed. Improved upper bounds can only make this already demanding requirement even more demanding. We therefore turn to moderately high dimensions, where we show that very large finite separations can be certified despite substantial noise and loss.

\textit{Witnessing scalable quantum advantage.---} We propose the following family of linear witnesses. Alice's input is a Haar-random unit-vector $x\in\mathbb{C}^d$ and Bob's input is a Haar-random unitary $y\in \mathrm{SU}(d)$ whose columns we  denote $\{y_1,\ldots,y_d\}$. We choose coefficients in \eqref{linearwitness} to represent the average deviation from uniform overlap, yielding  the witness
\begin{equation}\label{Sscore}
	S=\int dx\, dy\, \sum_{b=1}^d \left(\left|\braket{x}{y_b}\right|^2-\frac{1}{d}\right) p(b|x,y).
\end{equation} 
Thus, the goal is to output the label of the column in $y$ that has the largest overlap with $x$. Moreover, we will include an additional outcome, $b=\varnothing$, representing a no-detection event. This will be useful for the analysis of losses and we keep track of it through the average detection rate
\begin{equation}\label{Pscore}
	P=\int dx\, dy\, p(b\neq \varnothing|x,y).
\end{equation} 
Importantly, we impose no restriction on how losses arise in the classical model. In particular, Bob may selectively withhold his output depending on the received message, his measurement setting and the shared randomness. Bounding the witness as a function of the detection probability therefore allows us to certify quantum advantage without invoking the fair-sampling assumption.

Let us begin with considering a  quantum protocol for this task. Alice reads $x$ and prepares the corresponding state $\ketbra{x}$. She sends it to Bob who measures the orthonormal basis defined by the columns of $y$. He obtains outcome $b$ with probability $\left| \braket{x}{y_b}\right|^2$. To make this quantum protocol a reasonable benchmark for noise and loss, we instead subject Alice's state to isotropic noise, namely $\rho_x =v\ketbra{x}+\frac{1-v}{d}\mathds{1}$ where $v\in[0,1]$ is the visibility. Losses can be accounted for by Bob's measurements having an efficiency $\eta\in[0,1]$, rendering  his POVMs $M_{b|y} = \eta \ketbra{y_b}$ and  $M_{\varnothing|y}=\left(1-\eta\right)\mathds{1}$.
The resulting noisy and lossy quantum correlations become $p_Q(b|x,y)=\eta\left(v|\langle x|y_b\rangle|^2+\frac{1-v}{d}\right)$ for $b\neq \varnothing$ and $p_Q(b=\varnothing|x,y)=1-\eta$. Calculating Eqs~\eqref{Sscore} and \eqref{Pscore} yields  
\begin{equation}\label{Qprotocol}
	S_Q = \eta v\frac{d-1}{d(d+1)}, \qquad\qquad P_Q=\eta.
\end{equation}
Next, we determine how much advantage this protocol yields. To that end, we consider the capabilities of classical models.

Although the optimal classical value of $S$ as a function of $P$ and $m$ remains unknown, we derive two upper bounds. The simpler bound, presented in Appendix~\ref{AppSimpleBound}, suffices to establish the qualitative scaling of the certifiable classical cost. Here, we refine its underlying techniques to obtain a stronger bound. The intuition is that each message defines a response strategy for Bob which, averaged over his random measurement basis, performs well only for a small fraction of Alice's possible input states. As a consequence of concentration of measure, this fraction rapidly diminishes with increasing dimension, forcing Alice to use a large message alphabet to achieve a high average score. The following result makes this intuition quantitative.

\begin{result}\label{ResultHaar}
	Every classical protocol using an alphabet of at most $m$ messages satisfies
	\begin{equation}\label{Haarbound}
		S \leq S_C(\alpha,\beta) \equiv \alpha P_C + \beta +m\,\kappa_d(\alpha,\beta),
	\end{equation}
	where $\alpha,\beta\geq 0$ are free parameters and $\kappa_d(\alpha,\beta)$ is a dimension-dependent coefficient given	 in Appendix~\ref{AppHaarbound}.	
\end{result}

\begin{proof}
A proof sketch is given in End Matter part \ref{EMHaar}. The backbone of the proof is an analysis of the spectral constraints in Bob's response functions provided in Appendix~\ref{AppHaarbound}. 
\end{proof}
Since Result~\ref{ResultHaar} provides a bound for every valid choice of the free parameters, the best bound in this family is obtained by minimising over them, namely 
\begin{equation}\label{minHaarBound}
	S_C \equiv	\min_{\alpha,\beta} S_C(\alpha,\beta).
\end{equation}
This minimisation, together with the evaluation of $\kappa_d$, can be addressed numerically. But before we present those results, let us gain some qualitative analytical insights from Result~\ref{ResultHaar}.

To this end, let us first make a concrete parameter choice by using Eq~\eqref{Qprotocol} to choose  $\alpha=S_Q/(2\eta)$ and $\beta=S_Q/4$. In the limit of large $d$, we are able to obtain an analytical bound on $\kappa_d$ (see  Appendix~\ref{AppHaarAsymptotics}). Using it in Eq~\eqref{Haarbound} provides a closed-form bound on $S$ for classical models. When applied to our quantum protocol, it certifies a classical alphabet of size
\begin{equation}\label{boundanaltic}
m\ge\frac{\eta v d}{e(d+1)\log(ed/2)}
\exp\!\left[\frac{v d(d-1)}
{2(d+1)\log(e d/\eta)}\right].
\end{equation}
While not necessarily optimal, this lower bound is already superpolynomial  in $d$ and its leading exponent is independent of $\eta$. It shows not only that these tests can scale well, but also that they can become highly tolerant to losses. Equivalently, when communication is quantified in bits and qubits, Eq~\eqref{boundanaltic} establishes an exponential separation between classical and quantum communication, for any $\eta$ and $v$.

\begin{figure}
	\includegraphics[width=0.95\columnwidth]{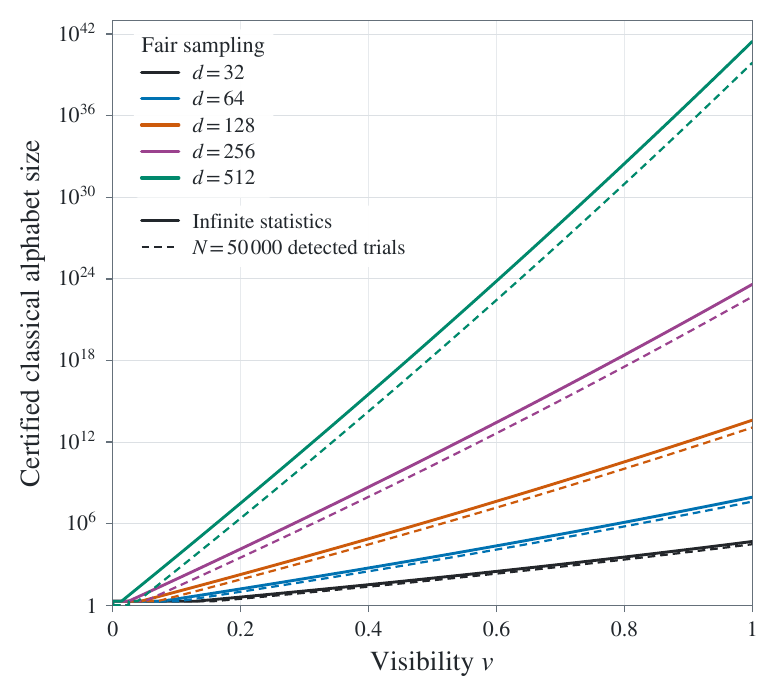}
	\caption{Certified bound on classical simulation cost versus visibility for different choices of $d$ under fair sampling. Solid lines represent infinite statistics. Dashed lines represent $N=50\,000$ randomly chosen settings with $p$-value of $1\%$ and a statistical power of $95\%$.}\label{fig_classical_cost_fair_sampling}
\end{figure}

Another aspect that can be revealed analytically from Result~\ref{ResultHaar} is the analysis of lossless scenarios ($P=\eta=1$). This is the natural setting for  proof-of-principle experiments, where we assume  fair sampling, namely that undetected events can be safely discarded. In this case we may optimally choose $\alpha=0$. This brings enough simplification that we can place a closed-form analytical upper bound on $\kappa_d$ and then evaluate its minimum over $\beta$ (see Appendix~\ref{AppSimplifiedHaar}).  Applied to our quantum correlations \eqref{Qprotocol} with $\eta=1$, this certifies a classical alphabet of size at least 
\begin{equation}\label{fairsample}
m\geq C_d\left(1-\frac{v(d-1)}{(d+1)(H_d-1)}\right)^{-(d-1)},
\end{equation}
where $C_d$ is a constant given in Appendix \ref{AppSimplifiedHaar} such that $C_d\sim2/e$ for large $d$, and $H_d=\sum_{k=1}^d 1/k$ is the Harmonic number. Since the fraction goes roughly as $v/\log d$, the exponent will dominate and therefore rapidly increase the certified classical alphabet when the dimension increases. For instance, at unit visibility, putting $d=32, 64, 128$ certifies roughly $50$ thousand, $90$ million and $40$ trillion classical symbols respectively. Since these results still rely on bounding $\kappa_d$, we have compared them to numerical computation of $\kappa_d$ and found that Eq~\eqref{fairsample} retains most of the certification capability of Result~\ref{ResultHaar} under the fair sampling assumption. We plot in solid lines in Fig~\ref{fig_classical_cost_fair_sampling} the analytical results based on Eq~\eqref{fairsample} for  different visibilities.   For example, at a reasonable visibility such as $v= 80\%$, $d=64, 128, 256$ are sufficient to rule out a classical alphabet of size a million, billion and quintillion respectively.

\begin{figure}[t!]
	\includegraphics[width=0.95\columnwidth]{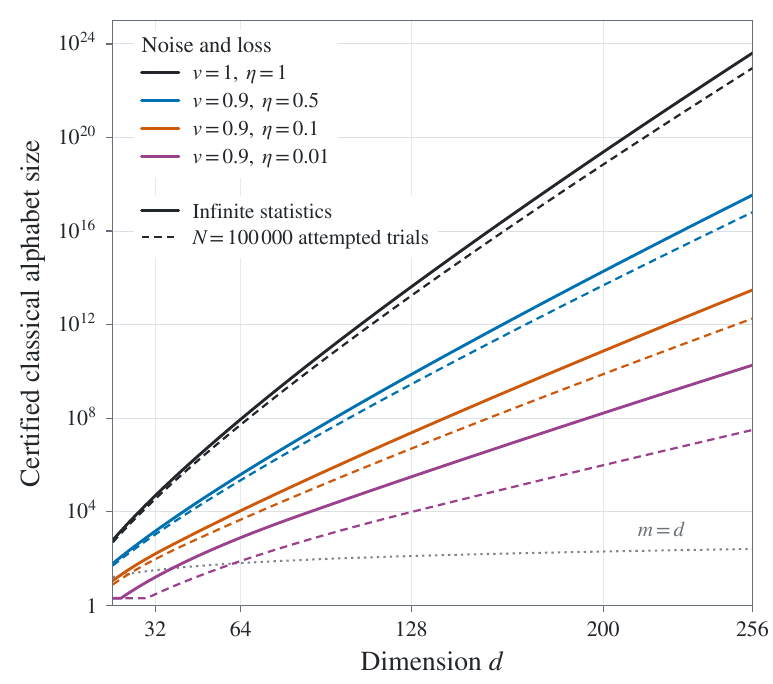}
	\caption{Certified bound on classical cost versus dimension for different choices of visibility and efficiency. Solid lines represent infinite statistics. Dashed lines represent $N=100\,000$ randomly chosen settings with $p$-value of $1\%$ and a statistical power of $95\%$.}\label{fig_classical_cost}
\end{figure}

We can now depart from the fair sampling assumption and benchmark the classicality tests against the noisy and lossy quantum correlations \eqref{Qprotocol} by numerically searching over  $\alpha$ and $\beta$ for Eq~\eqref{minHaarBound}. The results are presented in solid lines in  Fig~\ref{fig_classical_cost}, as a function of $d$. As a reference, we include the solid black line, which represents the ideal performance of our witness, i.e.~under noiseless and lossless conditions. For instance, to rule out a million sized alphabet at $v=90\%$ and $\eta=10\%$ we require at least $d=101$. To do the same at reduced efficiency $\eta=1\%$, we need at least $d=142$. Thus, a moderate increase in dimesion can compensate an order of magnitude decrease in efficiency, in qualitative agreement with our observations from Eq~\eqref{boundanaltic}. 

\textit{Finite analysis.---} We have seen that  scalable quantum advantage in the prepare-and-measure scenario can survive both noise and loss. However, we have so far assumed that Alice and Bob have access to continuously many inputs and infinite trials,  which is not compatible with realistic experiments. In order to remove this idealisation, we develop a finite statistics analysis in which Alice and Bob sample finitely many Haar-random settings from their continuous input spaces. We will show that this is sufficient to realise large  quantum advantage at high statistical confidence.

Let the parameters $\alpha$ and $\beta$ be fixed before starting the experiment. Alice samples a set of $N$ Haar-random pure states $x_i$. The inputs may be generated in advance, provided that they are revealed to the devices only in their respective trials. Similarly,  Bob independently samples $N$ Haar-random orthonormal bases $y_i=(y_{i,1},\ldots,y_{i,d})$. In the $i$'th round, we associate the outcome $b_i$ to the random variable
\begin{equation}\label{eq:score_main}
 X_i=\mathbf1_{b_i\ne\varnothing}
 \left(\abs{\braket{x_i}{y_{i,b_i}}}^2-\frac1d-\alpha\right), 
\end{equation}
with $X_i=0$ for the no-detection outcome $b_i=\varnothing$. By construction, $X_i$ is the single-trial estimate of the quantity $S-\alpha P$ used in the witness test \eqref{Haarbound}. Indeed, applying Result \ref{ResultHaar} whenever a classical protocol is possible,  it satisfies
\begin{equation}\label{eq:cond_test_N}
\begin{aligned}
\E_C[X_i]&=\int dx_i dy_i \sum_{b_i=1}^d X_i \,p_C(b_i| x_i, y_i)\\
&=S_C-\alpha P_C\le \beta+m\, \kappa_d(\alpha,\beta).
\end{aligned}
\end{equation}
Since this bound holds in every trial, conditioned on the previous history, we can construct a variable that accumulates evidence against the classical model over all $N$ trials. We define $E_N=\prod_{i=1}^N (1+\gamma X_i)/(1+\gamma(\beta+m\kappa_d))$, where $\gamma$ is a free parameter fixed before the experiment and satisfying $0<\gamma<(\alpha+1/d)^{-1}$, which ensures that every factor is positive. Each factor exceeds unity if and only if the observed score $X_i$ exceeds the classical bound in Eq~\eqref{eq:cond_test_N}. Moreover, each factor has conditional expectation at most one under any classical $m$-message model. As shown in Appendix \ref{AppFinite:test}, this implies $\mathbb{E}_C[E_N]\leq 1$, also when the devices have memory between trials. Large observed values of $E_N$ therefore provide evidence against such models. Since $E_N$ is nonnegative, Markov's inequality gives $\Pr_C(E_N\geq 1/\varepsilon)\leq \varepsilon\mathbb{E}_C[E_N]\leq\varepsilon$. Thus, an observed value of $E_N$ that exceeds unit yields the valid $p$-value $E_N^{-1}$. Rearranging the terms in the probabilistic inequality,  we get the following result.

\begin{result}\label{ResultStats}
For parameters $\alpha,\beta\geq 0$ and $0<\gamma<(\alpha+1/d)^{-1}$ fixed before the experiment, the observed scores $\{X_i\}_{i=1}^N$ from Eq~\eqref{eq:score_main} exclude, at significance level $\varepsilon$, every classical model with message alphabet size $m<m_N$, where
\begin{equation}\label{alphabetboundfinite}
m_N=\frac1{\kappa_d\gamma}
\left[ \exp\!\left(\frac1N\sum_i\log(1+\gamma X_i)+\frac{\log\varepsilon}{N}\right)-1 -\gamma\beta\right].
\end{equation}
\end{result}

Result~\ref{ResultStats} allows us to bound the classical alphabet size from finite experimental data at a chosen significance level. We also address the probability that the quantum protocol successfully certifies a given alphabet size, known as the statistical power. In particular, we consider a significance level of $1\%$ and a statistical power of at least $95\%$. The results for the fair-sampling and general cases are displayed as dashed lines in Figs~\ref{fig_classical_cost_fair_sampling} and \ref{fig_classical_cost}, respectively, with the derivation given in Appendix~\ref{AppFinite:quantum}.

We find that a reasonable number of trials suffices to approach the infinite-statistics certification, even in large dimensions. For instance, at visibility $v=90\%$ and detection efficiency $\eta=10\%$, we can rule out a classical alphabet of one million symbols with $N=100\,000$ trials already at $d=113$, only twelve dimensions above the infinite-statistics threshold. This modest increase in dimension reflects a more general property of our test. Indeed, for any fixed significance level and statistical power, the alphabet size certifiable under the quantum model satisfies
\begin{equation}\label{eq:m_comparison}
m_{\infty}(d,v_{\mathrm{eff}},\eta)
\leq m_N(d,v,\eta)
\leq m_{\infty}(d,v,\eta),
\end{equation}
where $m_\infty$ denotes the infinite-statistics certification and $v_{\mathrm{eff}}=v-\Delta_N\,(d+1)/(d-1)$, with $\Delta_N=O(1/\sqrt{\eta N})$ independent of $d$ (see Appendix~\ref{App_finitestat_expsep}). Consequently, for any fixed visibility and detection efficiency, we can make the effective visibility arbitrarily close to the actual visibility with a number of trials independent of the quantum dimension. Importantly, this implies that the asymptotic exponential separation established in Eq~\eqref{boundanaltic} persists even with a fixed number of experimental trials.

\textit{Discussion.---} Our results identify a new regime of testable quantum advantage in prepare-and-measure experiments, in which quantum systems of moderate dimension generate correlations whose classical simulation requires message alphabets many orders of magnitude larger. Whereas earlier optical communication experiments have demonstrated large advantages over the best-known classical protocols \cite{Kumar2019, Yacoub2026} or without permitting shared randomness \cite{Guan2016}, our proposal provides an efficiently evaluated statistical test that excludes every classical protocol below a certified message-alphabet size.

A natural platform for realising our proposal is single photons encoded in spatial, path, temporal or frequency modes. The key requirements are high-dimensional state preparation, rapid switching between settings and programmable measurements in arbitrary bases. Among these, the latter is likely the most challenging to meet. However, this challenge can be substantially alleviated by adapting our witness to binary measurements (see also Ref~\cite{Binarisation}). Bob need only project onto a Haar-random pure state and record whether or not his detector clicks. Remarkably, as shown in Appendix~\ref{AppSingleDetector}, the simpler classical bound of Appendix~\ref{AppSimpleBound} keeps its full tolerance to noise and loss. The price of this simplification is a factor $d$ increase in the number of trials in our finite-statistics guarantee. Encouragingly, recent demonstrations of high-dimensional state preparation and measurement on silicon chips \cite{Wang2018, Bao2023}, universal 20-mode integrated interferometers \cite{Taballione2023}, programmable projections onto superpositions of up to 64 frequency bins \cite{De2024}, and GHz-speed electro-optic control of single photons \cite{Sund2023} pave the way towards an experimental realisation of our proposal

Our proposal may be seen as a first step towards testable quantum communication advantage on this scale. We anticipate that the experimental requirements can be further reduced, and the quantum advantage further increased, by developing alternative communication tasks or exploring more sophisticated scenarios. A promising example of the latter is the prepare-and-broadcast scenario \cite{Sarubi2026}, where the singularity of the classical simulation cost arises already for qubits, compared with $d=4$ in the prepare-and-measure scenario, and the cost grows as a power-law in the inverse preparation noise and exponentially in the dimension \cite{Svegborn2026}. Such scenarios may therefore enable even larger advantages while operating at substantially lower quantum dimensions.\\

\begin{acknowledgements}
The project is financially supported by the Swedish Research Council under Contract No. 2023-03498, the Swedish Foundation for Strategic Research, by the Knut and Alice Wallenberg Foundation through the Wallenberg Center for Quantum Technology (WACQT), by the Crafoord Foundation and by the Royal Physiographic Society of Lund. The work of A.B.~was supported in part by a grant of access to OpenAI models through the ChatGPT for Academic Researchers program.

\textit{AI statement.---} The authors provided the vision, the questions and the main  conceptual ideas. ChatGPT (versions 5.6 and 6) derived the initial versions of almost all the technical results presented in this work. The authors evaluated and selected the resulting arguments, and refined their presentation to meet academic standards.

\end{acknowledgements}

\bibliography{references}

\section*{End Matter}

\subsection{Alternative proof of unbounded classical cost}\label{EMCarlos}
We prove that the classical cost of simulating quantum correlations in $d=4$ is unbounded. Our proof is an alternative to that provided in Ref~\cite{Gois2026}.  Note that the result directly implies that the cost is unbounded for any $d\geq 4$. 

Let $x$ and $y$ be Haar-distributed four-dimensional orthogonal complex unit vectors.  Before the experiment, Alice selects a vector $v$ and an angle $\theta$. She prepares the state $\ket{x}$, applies the unitary  $U_\theta=\mathds{1}+\left(e^{i\theta}-1\right)\ketbra{v}$ and relays $U_\theta \ket{x}$ to Bob who performs the click or no-click measurement $\{\ketbra{y},\mathds{1}-\ketbra{y}\}$. The click-probability becomes $p_Q(0|x,y)=  4\sin^2\frac{\theta}{2}\left|\braket{y}{v}\right|^2 \left|\braket{v}{x}\right|^2$. We are interested in the average click-rate, namely
\begin{equation}\label{Qclickrate}
P_Q(\theta) \equiv \int_{x\perp y}\!\!\! dx\,dy\ p_Q(0|x,y) = \frac{1}{5}\sin^2\left(\frac{\theta}{2}\right)
\end{equation}
where we have used standard Haar-moment identities to compute the integrals. 	

In a classical model, the average click-rate is $P_C= \int_{x\perp y}dx\,dy \, p_C(0|x,y)$. Our goal is to determine the cost of such a model when it achieves $P_C(\theta)=P_Q(\theta)$ for every $\theta$. When $\theta=0$ we have $P_Q(0)=0$, which means the integrand in $P_C$ vanishes for almost every $\lambda$ and message contribution. Fix such a $\lambda$ and $c$. Denote for simplicity $f(x)=p_A(c|x,\lambda)$ and $h(y)=p_B(0|c,y,\lambda)$. In Appendix~\ref{AppProofLemma} we prove a lemma with the following essential content: for any measurable $f$ and $h$ such that $\int_{x\perp y} dx\,dy\,f(x)h(y)=0$,  consider the quantity 
\begin{equation}
G(\theta) = \int_{x\perp y} dx\,dy\,f(U_\theta x)h(y).
\end{equation}
The lemma shows that there exists a finite constant $C$, independent of $f,h$ and $\theta$, such that $0\leq G(\theta)/\theta^2\leq C$ for every $\theta>0$, and that for each fixed pair $f,h$, we have $\lim_{\theta\rightarrow0^+} G(\theta)/\theta^2=0$.	

In the classical model, we write the average click-rate as
\begin{equation}\label{exprclassical}
P_C(\theta)=\int d\lambda\,p(\lambda)\sum_{c=1}^M g(\theta,c,\lambda),
\end{equation}
where
\begin{equation}
g(\theta,c,\lambda)=\int_{x\perp y}dx\,dy\,p_A(c|U_\theta x,\lambda)p_B(0|c,y,\lambda).
\end{equation}
Applying the lemma to $g(\theta,c,\lambda)$, it follows that  the ratio $g/\theta^2$ is bounded and that it tends to zero when $\theta\rightarrow 0^+$.	By dominated convergence, it follows that 
\begin{align}\nonumber
\lim_{\theta\rightarrow 0^+}\frac{P_C(\theta)}{\theta^2}&=\lim_{\theta\rightarrow 0^+}\int d\lambda\, p(\lambda ) \sum_{c=1}^M \frac{g(\theta,c,\lambda)}{\theta^2} \\
&=\int d\lambda\, p(\lambda ) \sum_{c=1}^M \lim_{\theta\rightarrow 0^+} \frac{g(\theta,c,\lambda)}{\theta^2} =0
\end{align}
This gives a contradiction with the quantum model because from Eq~\eqref{Qclickrate} we have $\lim_{\theta\rightarrow 0^+}\frac{P_Q(\theta)}{\theta^2} =\frac{1}{20}$. We conclude that no finite $M$ is sufficient to classically model the quantum correlations.

\subsection{Proof of Result~\ref{ResultLinWitness}}\label{EMLinWitess}
The algebraic maximum of any linear witness corresponds to $W^{\mathrm{alg}}_\mathrm{lin}=\int dx\, dy\, a_{xy}$ where $a_{xy}=\max_{b} w_{bxy}$. Suppose the quantum value of the witness under $d$-dimensional communication is lower than the algebraic value. Then a classical model can make a finite partition of Alice's input space and by selecting the number of partitions, $M$, increasingly large it can approximate the algebraic value arbitrarily well, thereby exceeding the quantum limit with finite $M$. The more interesting situation is a witness where the quantum value equals the algebraic value. This means that whenever $p_Q(b|x,y)>0$ we have $w_{bxy}=a_{xy}$. Thus, all possible outcomes are associated with the same payoff. This gives the linear witness the freedom to not reproduce $p_Q$ but only its total weight on the possible outcomes. This means that only need to find a classical simulation that only outputs outcomes having nonzero probability in $p_Q$.

To this end, let $\{\ket{\phi_1},\ldots,\ket{\phi_m}\}$ be a list of pure states agreed in advance between Alice and Bob. Choose $m$ large enough so that the states can be chosen to have the following property: for every quantum state $\ket{\psi_x}$ there exists a state in the list, $\ket{\phi_k}$, such that $\left|\braket{\psi_x}{\phi_k}\right|^2> 1-1/d$. Alice sends the message $c=k$ to Bob. Bob needs only to make sure that his output is not impossible in the quantum protocol. To this end, he considers the POVM he aims to simulate, $\left\{M_{b|y}\right\}_b$, and selects an outcome that satisfies $\bracket{\phi_k}{M_{b|y}}{\phi_k}/\tr(M_{b|y}) \geq 1/d$ whenever $\tr(M_{b|y})\neq0$.  Such a $b$ always exists because $\bracket{\phi_k}{M_{b|y}}{\phi_k}-\tr(M_{b|y})/d$ sums over $b$ to $0$. To prove that this choice of outcome does the job, suppose by contradiction that the quantum protocol forbids it. This means $\bracket{\psi_x}{M_{b|y}}{\psi_x}=0$ which means $M_{b|y}\ket{\psi_x}=0$. Let us now decompose $\ket{\phi_k}=\alpha \ket{\psi_x}+\ket{\psi_x^\perp}$, where $\braket{\psi_x}{\psi_x^\perp}=0$, the expansion coefficient is $\alpha=\braket{\psi_x}{\phi_k}$ and $\ket{\psi_x^\perp}$ is unnormalised. By construction, its norm becomes $\|\psi_x^\perp\|^2=1-\left|\braket{\phi_k}{\psi_x}\right|^2<1/d$. Hence,
\begin{align}\nonumber
\bracket{\phi_k}{M_{b|y}}{\phi_k} &= \bracket{\psi_x^\perp}{M_{b|y}}{\psi_x^\perp}\\
& \leq \|\psi_x^\perp\|^2 \tr(M_{b|y}) < \frac{\tr(M_{b|y})}{d},
\end{align}
which contradicts the rule Bob used to select his output. The extension of this proof to mixed states is direct: Alice decomposes her mixed state into a convex combination of pure states and follows the above argument for each pure state.

\subsection{Proof of Result~\ref{ResultCostBound}}\label{EMCostBound}
Let $\lambda=\{\ket{\phi_1},\ldots,\ket{\phi_m}\}$ be a list of $m$ independent Haar-random pure states, shared by Alice and Bob independently of their inputs. For a pure state $\ket{\psi}$, Alice selects the closest element of the list and sends its label, $c=\arg\max_k \left|\braket{\psi}{\phi_k}\right|^2$. Bob samples his output from $\bracket{\phi_c}{M_{b|y}}{\phi_c}$.

Define the infidelity $Z_k=1-\left|\braket{\psi}{\phi_k}\right|^2$. Haar invariance gives $P(Z_k\leq z)=z^{d-1}$ for $0\leq z\leq1$, so the variables $U_k=Z_k^{d-1}$ are independent and uniform on $[0,1]$. The selected state has infidelity $Z_{\mathrm{min}}=(\min_k U_k)^{1/(d-1)}$. Since $\expect{\min_k U_k}_\lambda=1/(m+1)$, we use Jensen's inequality for concave functions  to obtain a bound on the infidelity
\begin{equation}
\mathrm{e}\equiv\expect{Z_{\mathrm{min}}}_\lambda \leq\left(\frac{1}{m+1}\right)^{\frac{1}{d-1}}.
\end{equation}
Choosing $m=\lfloor[\delta(d-1)]^{-(d-1)}\rfloor$ gives $\mathrm{e}< \delta(d-1)$. 

We now make the observation that the error due to the approximation becomes isotropic after we average over $\lambda$. Specifically, the averaged selected state is invariant under every unitary that preserves  $\ket{\psi}$ while its overlap with $\ket{\psi}$ is $1-\mathrm{e}$. Hence,
\begin{equation}\label{genstate}
\expect{\ketbra{\phi_c}}_\lambda =t\ketbra{\psi}+\frac{\mathrm{e}}{d-1}\mathds{1},
\end{equation}
with $t=1-\frac{d\mathrm{e}}{d-1}>0$. Thus, the classical protocol acts as a depolarisation. We can compensate for that by targeting not directly Alice's state but instead  $\sigma_x=(\rho_x-\frac{\mathrm{e}}{d-1}\mathds{1})/t$. Note that it is by construction a valid state.  If Alice makes a pure-state decomposition of $\sigma_x$ and privately samples a constituent according to its weight and applies the above protocol to it, she generates  by Eq~\eqref{genstate} the desired state $t\sigma_x+\frac{\mathrm{e}}{d-1}\mathds{1}=\rho_x$.

\subsection{Proof of Result~\ref{ResultHaar} (short version)}\label{EMHaar}
We fix the shared variable $\lambda$ and omit it from the response functions. For each message $c$, define Bob's average detection probability  by $q_c =\int dy\,\sum_{b} p_B(b|c,y)$ and his  effective response  by $B_c = \int dy\,\sum_{b=1}^d p_B(b|c,y)\left(\ketbra{y_b}-\frac{\mathds{1}}{d}\right)$. The outcome $b=\varnothing$ contributes to neither quantity. We choose the coefficient $\kappa_d(\alpha,\beta)$ so that it satisfies
\begin{equation}\label{kappaproperty}
\int dx\,\left(\bracket{x}{B_c}{x}-\alpha q_c-\beta\right)_+ \leq \kappa_d(\alpha,\beta) \qquad \forall c, p_B,
\end{equation}
where $(z)_+=\max\{z,0\}$.  For our fixed $\lambda$, the score and detection rate are
\begin{align}\nonumber
S_\lambda &= \sum_{c=1}^m\int dx\,p_A(c|x)\bracket{x}{B_c}{x},\\
P_\lambda &= \sum_{c=1}^m\int dx\,p_A(c|x)q_c.
\end{align}
Using $\sum_c p_A(c|x)=1$ and the normalisation of the Haar-measure, we obtain
\begin{align}\label{stepproof}\nonumber
S_\lambda&-\alpha P_\lambda-\beta =\sum_{c=1}^m\int dx\,p_A(c|x)
\left[\bracket{x}{B_c}{x}-\alpha q_c-\beta\right]\ \\
&\leq\sum_{c=1}^m\int dx\,
\left(\bracket{x}{B_c}{x}-\alpha q_c-\beta\right)_+ \leq m\kappa_d(\alpha,\beta).
\end{align}
Averaging Eq~\eqref{stepproof} over $\lambda$ with density $p(\lambda)$ gives the final result in Eq~\eqref{Haarbound}. 

Thus, the key remaining step is to understand how to actually determine the coefficients $\kappa_d(\alpha,\beta)$. In Appendix~\ref{AppHaarbound} we address this question.

\appendix
\onecolumngrid
\newpage

\section{Proof of lemma from section~\ref{EMCarlos}}\label{AppProofLemma}

We prove the technical lemma used in End Matter to show that the classical cost of  quantum correlations for $d\geq 4$ is unbounded.

\begin{lemma}\label{Lemma1}
	Let $f,h:\mathbb{CP}^3\to[0,1]$ be measurable functions such that $\int_{x\perp y} dx\,dy\,f(x)h(y)=0$, with integration over uniformly distributed orthogonal pairs. For a fixed unit vector $v$ and angle $\theta$, define
	\begin{equation}
		G(\theta) = \int_{x\perp y} dx\,dy\,f(U_\theta x)h(y),\qquad U_\theta=\mathds{1}+\left(e^{i\theta}-1\right)\ketbra{v}
	\end{equation}
	There exists a finite constant $C$, independent of $f,h$ and $\theta$, such that $0\leq G(\theta)/\theta^2\leq C$ for every $\theta>0$. Moreover, for each fixed pair $f,h$,
	\begin{equation}
		\lim_{\theta\rightarrow0^+}\frac{G(\theta)}{\theta^2}=0.
	\end{equation}
\end{lemma}

Begin with defining the convenient function $z(x)=\int_{x\perp y}dy\,h(y)$ and use it to express $G$ as
\begin{equation}\label{Gform}
G(\theta)=\int_{x\perp y}dx\,dy\,f(U_\theta x)h(y) =\int dx\,f(U_\theta x)z(x)=\int dx\,f(x)z(U_{-\theta}x).
\end{equation}
The second equality follows from the substitution $w=U_\theta x$, which preserves the Haar measure and puts all the $\theta$-dependence in $z$. This is useful because we will see that averaging gives $z$ the regularity needed for differentiation even though $h$ itself can be irregular.

Since $U_0=\mathds{1}$, we by assumption have  $G(0)=0$. Besides, $f$ and $z$ are nonnegative, so $,f(x)z(U_{0}x)=f(x)z(x)$ must vanish almost everywhere. Thus, apart from a set of points of measure zero, $f(x)>0$ implies $z(x)=0$. Our goal is to determine how quickly the $G(\theta)$ rises when we use $U_\theta$ to rotate away from these points. We can describe how the averaged response $z(x)$ changes as we rotate $x$ by defining the function
\begin{equation}
t_x(s)=z(U_sx).
\end{equation}
Our eventual goal will be to prove that
\begin{equation}\label{regularitybound}
\int dx\,|t_x''(s)|^2
\leq4\int dx\,|h(x)|^2.
\end{equation}
To get there, we need a few stepping stones.

\subsection{Averaging suppresses higher-degree components}
Make a polynomial expansion $h=\sum_{k\geq0}h_k$, where $h_k$ is the degree-$k$ component, orthogonal to all lower-degree polynomials.   Orthogonality then gives
\begin{equation}
\int dx\,|h(x)|^2 	=\sum_{k\geq0}\int dx\,|h_k(x)|^2.
\end{equation}
We can now average the expansion term by term to  write
\begin{equation}
z(x)=\sum_{k\geq0}\int_{x\perp y}dy\,h_k(y).
\end{equation}

Any polynomial of degree at most $k$ in the projector entries can be written as $a(y)=\tr(A P_y^{\otimes k})$ where $P_y=\ketbra{y}$ and for some matrix $A$ acting on $(\mathbb{C}^4)^{\otimes k}$.  We can therefore calculate its average using the standard Haar moment identity,
\begin{equation}\label{haarmoment}
\int_{x\perp y}dy\,P_y^{\otimes k}
=
\frac{\Pi_{\mathrm{sym}}(\mathds{1}-P_x)^{\otimes k}}
{\binom{k+2}{2}}.
\end{equation}
Here, $\Pi_{\mathrm{sym}}$ projects onto the symmetric subspace of $(\mathbb{C}^4)^{\otimes k}$. Since $y$ lies in the three-dimensional space $x^\perp$ (orthogonal to $x$), the relevant symmetric subspace is instead $\operatorname{Sym}^k(x^\perp)$. Since the two projectors commute, their product $\Pi_{\mathrm{sym}}(\mathds{1}-P_x)^{\otimes k}$ projects onto $\operatorname{Sym}^k(x^\perp)$. Counting the symmetrised basis states built from three basis vectors gives the dimension $\binom{k+2}{2}$. The identity \eqref{haarmoment} states that the average is the maximally mixed state on this subspace.

For $k\geq1$, expanding $(\mathds{1}-P_x)^{\otimes k}$, the only term containing $k$ projector factors is $(-1)^kP_x^{\otimes k}$. Every other term has degree at most $k-1$. Moreover, $\Pi_{\mathrm{sym}}P_x^{\otimes k}=P_x^{\otimes k}$ because $\ketbra{x}^{\otimes k}$ is already symmetric. Consequently,
\begin{equation}\label{averageremainder}
\int_{y\perp x}dy\,a(y)
=
\frac{(-1)^k}{\binom{k+2}{2}}a(x)+b(x),
\end{equation}
where the polynomial $b$ has degree at most $k-1$. This also shows that averaging does not increase polynomial degree. 
When $a=h_k$, the remainder $b$ vanishes. To see why, we first check that the averaged $h_k$ remains orthogonal to every lower-degree polynomial. For any polynomial $a$ of degree at most $k-1$, the inner product becomes
\begin{align}
	\int dx\,\overline{a(x)}
	\left[\int_{y\perp x}dy\,h_k(y)\right]=\int dy\int_{x\perp y}dx\,
	\overline{a(x)}\,h_k(y)=\int dy\,
	\overline{\left[\int_{x\perp y}dx\,a(x)\right]}
	h_k(y)
	=0,
\end{align}
where the last equality holds because the averaged $a$ still has degree at most $k-1$, whereas $h_k$ is orthogonal to every such polynomial.
Hence, we have obtained
\begin{equation}
\int_{y\perp x}dy\,h_k(y) 	=	\frac{(-1)^k}{\binom{k+2}{2}}h_k(x),
\end{equation}
and consequently
\begin{equation}\label{averageexpansion}
z(x)=\sum_{k\geq0} 	\frac{(-1)^k}{\binom{k+2}{2}}h_k(x).
\end{equation}
The main observation here is that the averaging has suppressed the $k$-degree contribution of $h$ by roughly a factor $k^2$.

\subsection{Controlling the phase derivatives}
We now examine the effect of differentiation. Choose coordinates in which $U_sx=(e^{is}x_1,x_2,x_3,x_4)$. Each projector entry is $(P_x)_{ij}=x_i\overline{x_j}$, so a product of at most $k$ entries contains at most $k$ components of $x$ and $k$ conjugate components. Under the rotation, each occurrence of $x_1$ contributes $e^{is}$, while each occurrence of $\overline{x_1}$ contributes $e^{-is}$. The resulting phase is therefore $e^{ins}$ with $|n|\leq k$. For fixed $k$, we can thus write
\begin{equation}\label{eq:hkFourier0}
h_k(U_sx)=\sum_{n=-k}^{k}a_n(x)e^{ins},
\end{equation}
where $a_n(x)$ collects the terms with phase frequency $n$. Differentiating twice gives
\begin{equation}\label{eq:hkFourier2}
\frac{d^2}{ds^2}h_k(U_sx)
=-\sum_{n=-k}^{k}n^2a_n(x)e^{ins}.
\end{equation}

To calculate the squared integral in Eq~\eqref{regularitybound}, we must account for cross terms between different frequencies. Because $U_sU_v=U_{s+v}$, shifting the starting point from $x$ to $U_vx$ shifts the phase by $v$, so $a_n(U_vx)=e^{inv}a_n(x)$. Haar invariance then gives
\begin{equation}
\int dx\,\overline{a_m(x)}a_n(x)
=
e^{i(n-m)v}\int dx\,\overline{a_m(x)}a_n(x).
\end{equation}
Since this holds for every $v$, the integral must vanish when $m\neq n$. Thus distinct phase frequencies are orthogonal, and their squared contributions add,
\begin{align}
\int dx\,
\left|\frac{d^2}{ds^2}h_k(U_sx)\right|^2 = \sum_{n=-k}^{k}n^4\int dx\,|a_n(x)|^2 \leq k^4\sum_{n=-k}^{k}\int dx\,|a_n(x)|^2 =k^4\int dx\,|h_k(x)|^2,
\end{align}
where the last equality uses the same orthogonality relation.

We now use this estimate to control the derivatives of the averaged response. Recall from Eq~\eqref{averageexpansion} that
\begin{equation}
t_x(s)=z(U_sx)
=\sum_k\frac{(-1)^k}{\binom{k+2}{2}}h_k(U_sx).
\end{equation}
First consider a finite polynomial of degree $N$ expansion, so we can differentiate term by term. This gives
\begin{equation}
t_x''(s)
=\sum_{k=0}^N\frac{(-1)^k}{\binom{k+2}{2}}
\frac{d^2}{ds^2}h_k(U_sx).
\end{equation}

To combine the different polynomial degrees, we use a second orthogonality: components of distinct degrees remain orthogonal after differentiation. Indeed,  from Eq.~\eqref{eq:hkFourier0} is clear that rotations preserve polynomial degree and the Haar inner product, so $h_k(U_sx)$ still has degree at most $k$ and remains orthogonal to every lower-degree polynomial. Similarly from Eq.~\eqref{eq:hkFourier2}, we notice that differentiating with respect to $s$ preserves these properties. Their squared contributions therefore add without cross terms. Applying the derivative estimate to each component gives
\begin{align}
\int dx\,|t_x''(s)|^2
&=\sum_{k=0}^N\frac{1}{\binom{k+2}{2}^{\,2}} 	\int dx\,\left|\frac{d^2}{ds^2}h_k(U_sx)\right|^2	\leq \sum_{k=0}^N\frac{k^4}{\binom{k+2}{2}^{\,2}} 	\int dx\,|h_k(x)|^2.
\end{align}
Now use the simple bound 
\begin{equation}
\frac{k^4}{\binom{k+2}{2}^{\,2}}=\left[\frac{2k^2}{(k+1)(k+2)}\right]^2 	\leq4,
\end{equation}
which gives us 
\begin{align}
\int dx\,|t_x''(s)|^2 \leq4\sum_{k=0}^N\int dx\,|h_k(x)|^2 =4\int dx\,|h(x)|^2,
\end{align}
which is the desired bound in Eq~\eqref{regularitybound}. 

While this calculation was for finite sums, it extends readily also to infinite sums. To see this, let 
\begin{equation}
	t_{x,N}(s)=\sum_{k=0}^{N}\frac{(-1)^k}{\binom{k+2}{2}}h_k(U_sx).
\end{equation}
Applying the same estimate to the difference between two partial sums gives, for $N>M$,
\begin{equation}\label{partialsumderivativebound}
	\int dx\,\left|
	\frac{d^2}{ds^2}t_{x,N}(s)
	-\frac{d^2}{ds^2}t_{x,M}(s)
	\right|^2
	\leq4\sum_{k=M+1}^{N}\int dx\,|h_k(x)|^2.
\end{equation}
Since $\sum_k\int dx\,|h_k(x)|^2=\int dx\,|h(x)|^2<\infty$, the right-hand side tends to zero as $M,N\to\infty$. The second derivatives therefore converge in mean square, with an error bound independent of $s$. The same reasoning applies to the sums themselves and their first derivatives, using the corresponding frequency factors $1$ and $n^2$ instead of $n^4$. Differentiation of the infinite sum is thus justified in the mean-square sense.

\subsection{Derivatives along the phase curves}
We now justify using ordinary calculus for the curves $t_x(s)=z(U_sx)$ and their average $G$. Averaging the previous bound over $s$ gives
\begin{equation}
	\int dx\,\frac{1}{2\pi}\int_0^{2\pi}ds\,|t_x''(s)|^2
	\leq4\int dx\,|h(x)|^2.
\end{equation}
The polynomial approximations and their first two derivatives converge in mean square over $(x,s)$. A subsequence therefore converges in mean square over $s$ for almost every $x$. Passing their integration identities to the limit gives versions of the curves satisfying
\begin{equation}
	t_x'(s)=t_x'(0)+\int_0^s du\,t_x''(u),	\qquad \qquad	t_x(s)=t_x(0)+\int_0^s du\,t_x'(u).
\end{equation}
Thus, for almost every $x$, the curve is continuously differentiable and its second derivative exists almost everywhere. These versions remain nonnegative: they agree almost everywhere with $z(U_sx)\geq0$, and continuity rules out a negative value at an isolated point.

For finite polynomial sums, differentiating $G(\theta)=\int dx\,f(x)t_x(-\theta)$ under the integral is immediate. By the estimate for differences of partial sums in Eq~\eqref{partialsumderivativebound}, the derivatives converge in mean square with an error bound independent of $s$. The same holds for the sums themselves and their first derivatives. By Cauchy--Schwarz, their averages against $f$ therefore also converge uniformly, allowing us to pass to the limit in the differentiation formulas,
\begin{equation}\label{Gderivatives}
	G'(\theta)=-\int dx\,f(x)t_x'(-\theta),	\qquad \qquad 	G''(\theta)=\int dx\,f(x)t_x''(-\theta).
\end{equation}
Here the derivatives inside the integrals are understood as mean-square limits. Since the approximating averages and their derivatives are continuous and converge uniformly, $G$ has continuous first and second derivatives, including at $\theta=0$.

Finally, Cauchy--Schwarz and Eq~\eqref{regularitybound} give
\begin{equation}\label{Gbound}
	|G''(\theta)|
	\leq \|f\|_2
	\left(\int dx\,|t_x''(-\theta)|^2\right)^{1/2}
	\leq2\|f\|_2\|h\|_2
	\leq2,
\end{equation}
where the last inequality uses $0\leq f,h\leq1$ and normalisation of the Haar measure.

\subsection{Behaviour at the zeros}
For almost every $x$, the curve $t_x$ is nonnegative and continuously differentiable. Every zero is therefore a minimum, so its first derivative vanishes there. At a nonisolated zero, other zeros approach arbitrarily closely. Since the first derivative vanishes at each of them, its difference quotients along these zeros are zero, so the second derivative, if it exists, must also vanish. The isolated zeros form a countable set, and the second derivative exists almost everywhere. Thus both derivatives vanish at almost every point of the zero set.

We need this conclusion at $s=0$, after averaging over $x$. Since $t_{U_sx}(u)=t_x(s+u)$ and $x$ and $U_sx$ have the same Haar distribution, the average of the squared derivative over states where the curve is zero is independent of the angle. It therefore equals its average over all angles, which is zero by the above argument. In particular,
\begin{equation}
	\int_{\{z(x)=0\}}dx\,|t_x^{(j)}(0)|^2=0,
	\qquad j=1,2.
\end{equation}
Here $t_x^{(j)}$ denotes the $j$'th derivative with respect to the angle: $t_x^{(1)}=t_x'$ and $t_x^{(2)}=t_x''$. At a fixed angle these derivatives are understood in the mean-square sense; along almost every curve they agree almost everywhere with the ordinary derivatives. Since the integrand is nonnegative, both derivatives vanish for almost every $x$ with $z(x)=0$.

Recall that $f(x)z(x)=0$ almost everywhere, so $f$ gives weight only to points where $z=0$. Eq~\eqref{Gderivatives} consequently gives $G(0)=G'(0)=G''(0)=0$. Integrating twice, we obtain
\begin{align}
	G(\theta)
	&=\int_0^\theta du\int_0^u ds\,G''(s)=\int_0^\theta ds\int_s^\theta du\,G''(s)=\int_0^\theta ds\,(\theta-s)G''(s) \leq \left(\sup_{0\leq s\leq\theta}|G''(s)|\right)
	\int_0^\theta(\theta-s)\,ds.
\end{align}
Using $\int_0^\theta(\theta-s)\,ds=\theta^2/2$, we find
\begin{equation}
	0\leq\frac{G(\theta)}{\theta^2}
	\leq\frac12\sup_{0\leq s\leq\theta}|G''(s)|
	\leq1,
\end{equation}
where the last inequality follows from Eq.~\eqref{Gbound}. This proves the uniform bound with $C=1$. Finally, continuity of $G''$ and $G''(0)=0$ imply that its supremum in absolute value on the shrinking interval $[0,\theta]$ tends to zero. Hence
\begin{equation}
	\lim_{\theta\to0^+}\frac{G(\theta)}{\theta^2}=0,
\end{equation}
which completes the proof.

\newpage
\section{Why Result~\ref{ResultCostBound} is likely suboptimal}\label{AppNoSR}
Result~\ref{ResultCostBound} is not tight. This is already apparent from the fact that it fails to reproduce the known finite classical cost for $d=2,3$ \cite{Renner2023, Gois2026} in the limit $\delta\rightarrow 0$. Also for $d\geq 4$ there is little reason to expect it to be even a good approximation of the  classical cost. A first reason is that the classical strategy used in the proof of the result is designed based on Haar sampling of pure states --- an approach selected for its mathematical simplicity rather than a reasonable claim to optimality. A second reason for the expected suboptimality of the result is that we can obtain a similarly scaling bound without using any shared randomness. 

\begin{result}\label{thm:finite-no-sr}
	If $\rho_x\succeq\delta\mathds{1}$ for every $x$ and $0<\delta<1/d$, the quantum probabilities $\tr(\rho_xM_{b|y})$ admit an exact classical simulation without shared randomness using an alphabet of size
	\begin{equation}\label{eq:no-sr-bound}
	m\leq\left\lceil\left(\frac{4}{\delta}\right)^{d-1}\right\rceil.
	\end{equation}
\end{result}
The proof is given below. This result too is likely suboptimal, but the fact that it has the same dependence on $\delta$ at fixed $d$ is already an argument that Result~\ref{ResultCostBound} likely is not close to optimal. This is because shared randomness is well-known to be a powerful  resource for classical models in prepare-and-measure scenarios (see e.g.~\cite{Hayashi2006, Bowles2014, Tavakoli2020b}).

\subsection{Proof of Result~\ref{thm:finite-no-sr}}
For  pure states  $P_\psi=\ketbra{\psi}$ and $P_\phi=\ketbra{\phi}$, define the trace-distance $D(P_\psi,P_\phi)=\sqrt{1-|\langle\psi|\phi\rangle|^2}$.  For Haar-random $\phi$ and fixed $\psi$, the overlap $t=|\langle\psi|\phi\rangle|^2$ is well-known to have  density $(d-1)(1-t)^{d-2}$. Hence the fraction of pure states within distance at most $r$ of any fixed pure state is
\begin{equation}
	\Pr[D(P_\psi,P_\phi)<r]
	=\int_{1-r^2}^{1}dt\,(d-1)(1-t)^{d-2}
	=r^{2d-2}.
\end{equation}
Successively choose projectors $P_1,\ldots,P_m$ at pairwise distances greater than $r$, until no further projector can be added. The balls of radius $r/2$ around the chosen projectors are disjoint, so by the above volume formula we have
\begin{equation}
	m\left(\frac r2\right)^{2d-2}\leq1.
\end{equation}
Now set $r=\sqrt{\delta}$ and the above equation gives  $m\leq\lfloor\left(\frac4\delta\right)^{d-1}\rfloor$.

Next, let $K$ be the convex hull of $P_1,\ldots,P_m$. We prove that every density operator $\rho\succeq\delta\mathds{1}$ belongs to $K$. Take any traceless Hermitian operator $H$, with largest and smallest eigenvalues $h_{\max}$ and $h_{\min}$. Choose an eigenvector $\psi$ for $h_{\max}$. The covering property shown above ensures that there exists a label $c$  such that $P_c=P_\phi$ with $|\langle\psi|\phi\rangle|^2\geq1-\delta$. Since the component of $\phi$ orthogonal to $\psi$ contributes at least $h_{\min}$,
\begin{equation}
	\tr(HP_c)
	\geq(1-\delta)h_{\max}+\delta h_{\min} \geq(1-d\delta)h_{\max},
\end{equation}
where the last step uses $h_{\min}\geq-(d-1)h_{\max}$, which follows from $\tr(H)=0$. On the other hand, $\rho=\delta\mathds{1}+(1-d\delta)\sigma$ for some state $\sigma$, so
\begin{equation}
	\tr(H\rho)=(1-d\delta)\tr(H\sigma)\leq(1-d\delta)h_{\max}\leq\max_c\tr(HP_c).
\end{equation}
The same inequality holds for every Hermitian $H$, since adding a multiple of the identity shifts all these expectation values equally. If $\rho$ lay outside the  set $K$, a separating hyperplane would provide an $H$ whose expectation at $\rho$ exceeds its maximum on $K$, contradicting this inequality. Thus $\rho\in K$.

We can now construct the protocol. Alice and Bob fix the collection $\{P_c\}_{c=1}^m$ in advance. For each input $x$, Alice chooses a decomposition
\begin{equation}
	\rho_x=\sum_{c=1}^{m}p_A(c|x)P_c,
	\qquad
	p_A(c|x)\geq0,
	\qquad
	\sum_{c=1}^{m}p_A(c|x)=1.
\end{equation}
She samples $c$ with private randomness and sends it to Bob. Bob samples $b$ according to $p_B(b|y,c)=\tr(P_cM_{b|y})$. The resulting probabilities are exactly
\begin{equation}
	\sum_{c=1}^{m}p_A(c|x)p_B(b|y,c)
	=\tr\left[\left(\sum_{c=1}^{m}p_A(c|x)P_c\right)M_{b|y}\right]
	=\tr(\rho_xM_{b|y}).
\end{equation}
No shared randomness is used, and the same collection works for all the preparations and measurements.

\section{Proof of the weaker witness bound}\label{AppSimpleBound}
Let us define 
\[
S=\int dx\, dy\, \sum_{b=1}^d \left(\left|\braket{x}{y_b}\right|^2-\frac{1}{d}\right) p(b|x,y),\qquad P=\int dx\, dy\, p(b\neq \varnothing|x,y).
\]
We show a simple bound over $S$ as a function of $P$ when a classical model with a message of size $m$ exists.  We will consider a prepare-and-measure scenario in which Alice prepares a $d$-dimensional state $\rho_x$ and Bob performs arbitrary POVMs $\{M_{b|y}\}_b$.  For simplicity in notation, define 
\begin{equation}
	(z)_+=\max\{z,0\}, \qquad s=\frac1{d-1},
	\qquad
	K=\frac12\left(1+\frac1d \right)^d.
	\label{eq:C-constants}
\end{equation}

\begin{result}[Simple classical bound]\label{ResultSimple}
	For $m\geq 2$ and $0<P_C\leq 1$, every classical protocol using an alphabet of at most $m$ messages satisfies
\begin{equation}
	S_C\leq \frac{P_C}{d s}
	\begin{cases}
		\displaystyle
		\left[1-\left(\frac{P_C}{K^2dm}\right)^{s/2}\right]^2,
		& m\leq d/P_C,\\[8pt]
		\displaystyle
		\left[1-\left(\frac{1}{Km}\right)^{s}\right]\left[1-\left(\frac{P_C}{Kd}\right)^s\right],
		& m\geq d/P_C.
	\end{cases}
\end{equation}
The branches agree at $m=d/P_C$.
\end{result}
For $P_C=0$, then $p(b|x,y)$ vanishes for almost all $(x,y)$, so also $S_C=0$.  Besides,  for $m=1$ Bob's response is independent of Alice input, $p(b|x,y)=p_B(b|y)$, so the mean projector in $S_C$ is $\mathds{1}/d$ and therefore again $S_C=0$. The proof of the main result relies on two inequalities:

\paragraph{First inequality.} Consider any measurable function $0\leq f\leq1$ on pure states, and define
\begin{equation}
	a=\int dx\,f(x),
	\qquad
	T_f=\int dx\,f(x)
	\left(\ketbra{x}-\frac{\mathds{1}}d\right).
\end{equation}
Then,  its Hilbert--Schmidt norm satisfies 
\begin{equation}
	\|T_f\|_2\leq \frac{a}{\sqrt{ds}}\left(1-\left(\frac{a}{K}\right)^s\right),
	\qquad
	\|T_f\|_2=\sqrt{\operatorname{tr}(T_f^2)}.
	\label{eq:C-norm}
\end{equation}
\paragraph{Second inequality.} There exist parameters $(u,j,k)$, each depending on $d$, such that for every $ 0\le a,b\le 1$ they satisfy
\begin{equation}
	ab\left[1-\left(\frac{a}{K}\right)^s\right]\left[1-\left(\frac{b}{K}\right)^s\right]
	\leq uab+ja+k.
	\label{eq:C-support}
\end{equation}
Here $(u,j,k)$ are defined in terms of two free parameters $0<a_0\le b_0 \le \frac12$ by
\[
u=\left[1-\left(\frac{a_0}{K}\right)^s\right]\left[1-(1+s)\left(\frac{b_0}{K}\right)^s\right],\qquad
 j=sb_0 \frac{b_0^s-a_0^s}{K^s},\qquad k=sa_0b_0\left(\frac{a_0}{K}\right)^s\left[1-\left(\frac{b_0}{K}\right)^s\right].
\]
We now assume these inequalities and derive directly the main result. The corresponding proofs of the inequalities are given at the end of this appendix.
\subsection{Proof based on the two auxiliary inequalities}
For a fixed shared randomness value $\lambda$ and a given value $c$ of the sent message, we first define two auxiliary functions $f_c(x), g_c(z)$ based on the local probability distributions of Alice and Bob respectively. The idea is to apply the bound \eqref{eq:C-norm} to both of them.

On the one hand, we define the probability of Alice to send the message $c$ given $\lambda$ by $f_c(x)=p_A(c|x,\lambda)$. The average over all input Haar states is then
\[
a_c=\int dx\, f_c(x)=\int dx\, p_A(c|x,\lambda), \qquad \sum_c a_c=1.
\]
On the other hand,  subject to Bob having selected the unitary column $z$ to perform his measurement, we consider the Haar-average over all input unitaries $y\in \mathrm{SU}(d)$ of the normalized detection rate. This is, for a message $c$ and randomness $\lambda$,
\[
g_c(z)=\frac{1}{d}\sum_{b=1}^d\E_y\left[p_B(b|y, \lambda, c) \mid  y_b=z\right].
\]
Notice that since $ p_B(b|y, \lambda, c)\leq 1$, we have $0\le g_c\le 1$. The associated average over all columns $z$ reads
\[
b_c=\int dz\, g_c(z)=\frac{1}{d}\sum_{b=1}^d\int dy\,  p_B(b|y, \lambda, c).
\]
Again,  $\sum_b p_B(b|y, \lambda, c)\leq 1$ implies $b_c\leq 1/d$.  For fixed $\lambda$,  we can rearrange the sums and integrals so that
\[
 P_\lambda=\int dx\, dy\, \sum_{b=1}^d \sum_{c} p_A(c|x, \lambda) p_B(b|y,\lambda,c)=d\sum_c a_c b_c.
 \]
Similarly, using the Haar distribution of both $x,y$ and the identity
$\Tr[(|x\rangle\langle x|-\mathds{1}/d)(|y\rangle\langle y|-\mathds{1}/d)]=|\langle x,y\rangle|^2-1/d$ gives 
 \[
 \begin{aligned}
 S_\lambda&= \sum_{c}\Tr(\left[\int dx\, p_A(c|x, \lambda)\left(\ketbra{x}-\frac{\mathds{1}}{d}\right)\right]\left[\sum_{b=1}^d \int dy\, p_B(b|y,\lambda,c)\left(\ketbra{y_b}-\frac{\mathds{1}}{d}\right)\right]) \\
 &=\sum_c\Tr(T_{f_c}\int dz\, \sum_{b=1}^d\E_y[p_B(b|y,\lambda,c) | y_b=z]\left(\ketbra{z}-\frac{\mathds{1}}{d}\right))=d\sum_c\Tr(T_{f_c} T_{g_c})\le d\sum_c \|T_{f_c}\|_2\|T_{g_c}\|_2,
\end{aligned}
\]
where in the last step we used Cauchy--Schwarz. Applying the  inequality \eqref{eq:C-norm} to each norm implies 
\begin{equation}\label{eq:sum}
 S_\lambda\le \frac1s \sum_c a_c b_c\left[1-\left(\frac{a_c}{K}\right)^s\right]\left[1-\left(\frac{b_c}{K}\right)^s\right].
\end{equation}
Applying now inequality \eqref{eq:C-support} directly on each term gives $S_\lambda\le  \frac{1}{d s}[uP_\lambda+dj+dmk]$, and averaging over the shared randomness leads to
\begin{equation}\label{eq:affine}
 S_C\le \frac{1}{d s}[uP_C+dj+dmk].
\end{equation}
It is left to choose the value of the constants $(u,j,k)$, equivalently $(a_0,b_0)$, to match the bound in Result \ref{ResultSimple}.  To this end,  when $m\ge d/P_C$ we take $a_0=1/m$, $b_0=P_C/d$, while for $2\le m\le d/P_C$ we take $a_0=b_0=\sqrt{P_C/(dm)}\le1/2$.

\subsection{Proof of inequality \eqref{eq:C-norm}}\label{App_Proof_Norm_Ineq}
We provide the proof of the inequality as a direct consequence of a technical Lemma, whose complete proof is given later.
\begin{lemma}\label{lem:spectral}
Let $M$ be any $d\times d$ traceless Hermitian matrix with unit Hilbert--Schmidt norm.  For any Haar-random state $x$, take $Z=\expval{M}{x}$.  For any real number $t$, a possible choice of $M$ that maximizes $\E_x[(Z-t)_+^2]$ has spectrum
\begin{equation}\label{eq:max_spectrum}
 \left(\frac1{\sqrt{ds}},-\sqrt{\frac{s}{d}},\ldots, -\sqrt{\frac{s}{d}} \right),
\end{equation}
where $s=1/(d-1)$.  Moreover, for every $t\le 1/\sqrt{ds}$, one has
\begin{equation}\label{eq:moment}
 \E_x[(Z-t)_+^2]\le\frac{2}{d(d+1)}\frac{(1-t\sqrt{ds})^{d+1}}{(ds)^{d}} 
\end{equation}
\end{lemma}
Now consider the following,
\[
\Tr(MT_f)=\int dx\,  f(x)Z=at+\int dx\,  f(x)(Z-t)\le at +\int dx\,  f(x)(Z-t)_+.
\]
Next we apply Cauchy--Schwarz, yielding 
\[
\int dx\,  f(x)(Z-t)_+\le \sqrt{\int dx\,  f(x)^2}\sqrt{\int dx\,  (Z-t)_+^2}\le\sqrt{\int dx\,  f(x)}\sqrt{\int dx\,  (Z-t)_+^2} =\sqrt{a\E_x[(Z-t)_+^2]},
\]
where we used that $f^2\leq f$. Hence
\begin{equation}
	\Tr(MT_f)\leq at + \sqrt{a\E_x[(Z-t)_+^2]}.
\end{equation}
If $a=0$, then $T_f=0$ directly.  For $a>0$ we choose $t$ so that
\[
1-t\sqrt{ds}=ds\left(\frac{2da}{d+1}\right)^{s}>0.
\] 
Now we apply Lemma~\ref{lem:spectral} to $\E_x[(Z-t)_+^2]$, which after some straightforward algebra gives	
\begin{equation}\label{eq:T_bound}
 \Tr(MT_f)\le\frac{a}{\sqrt{ds}}\left[1-\left(\frac{a}{K}\right)^s\right],
 \qquad K=\frac12\left(1+\frac1d \right)^d.
\end{equation}
Notice that $T_f$ is Hermitian and traceless by definition, so we can use the variational form of the Hilbert--Schmidt norm for traceless Hermitian matrices
\begin{equation}\label{eq:var_norm}
\| T_f\|_2=\sup_{M=M^\dagger, \,\tr(M)=0,\,\|M\|_2=1}\Tr(MT_f).
\end{equation}
Taking the supremum over $M$ in \eqref{eq:T_bound} proves \eqref{eq:C-norm}.  Now we proceed with the proof of the Lemma:
\begin{proof}
Denote the spectrum of $M$ by $\{\lambda_i\}_i$.  Then 
\[
Z=\expval{M}{x}=\sum_i \lambda_i p_i, \qquad p_i>0,\qquad \sum_i p_i=1.
\]
 Since $x$ is Haar-random, the variables $\{p_i\}_i$ are uniform over the simplex $\sum_i p_i=1$.  Instead of tackling directly the function $(Z-t)_+^2$, we first deal with smooth functions $\phi(Z)$ such that $\phi'''>0$. The goal is to maximize
$F(\lambda)=\E_x[\phi\left(Z\right)]=\E_{p}[\phi\left(\sum_i\lambda_i p_i\right)]$, or equivalently
\[
F(\lambda)=\int dx \, \phi(\expval{M}{x})=(d-1)!\int dp_i\, \phi\left(\sum_i\lambda_i p_i\right)\,\delta\left(1-\sum_i p_i\right), 
\]
where in the second step we have used the probability density function $f(p_1,\dots,p_d)=(d-1)!\, \delta(1-\sum_i p_i)$.  Here,  $(d-1)!$ is a normalization factor related to the volume of a $(d-1)$-dimensional simplex. Define the partial derivatives 
\[
F_i=\frac{\partial F(\lambda)}{\partial \lambda_i}=\E_p[p_i\phi'(Z)],\quad A_{ij}=\frac{\partial^2 F(\lambda)}{\partial \lambda_i\partial \lambda_j}=\E_p[p_ip_j\phi''(Z)],\quad C_{ijk}=\frac{\partial^3 F(\lambda)}{\partial \lambda_i\partial \lambda_j\partial \lambda_k}=\E_p[p_ip_jp_k\phi'''(Z)].
\]
Then,  for pairwise distinct indices $i,j,k$, integration by parts gives
\begin{align}
 F_i-F_j&=(\lambda_i-\lambda_j)A_{ij}=(\lambda_i-\lambda_j)\E_p[p_ip_j\phi''(Z)],\label{eq:split1}\\
 A_{ij}-A_{ik}
 &=(\lambda_j-\lambda_k)C_{ijk}=(\lambda_j-\lambda_k)\E_p[p_ip_jp_k\phi'''(Z)].\label{eq:split2}
\end{align}
Let us use these relations to prove that a maximizer $M$ only carries two different eigenvalues. Optimizing $F$ is a Lagrangian optimization problem subject to the constraints
\[
G_1\equiv\sum_i\lambda_i=0,\qquad G_2\equiv\frac12\left(\sum_i\lambda_i^2-1\right)=0.
\]
Let $\alpha, \beta$ be the associated Lagrangian multipliers, so we maximize $L=F-\alpha G_1-\beta G_2$.  At a maximum: $F_i=\alpha+\beta\lambda_i$. Three distinct eigenvalues $\lambda_i,\lambda_j,\lambda_k$ would make $A_{ij}$ and $A_{ik}$ equal to $\beta$ by \eqref{eq:split1}, so the expectations on the left of \eqref{eq:split2} are equal and cancel each other contradicting the strictly nonzero right side due to the premise $\phi'''(Z)>0$.  Thus, there are at most two possible values: $u>v$.

Suppose that $u$ is degenerate,  so $\lambda_i=\lambda_j=u$ and denote any index associated with $v$ by $k$, $\lambda_k=v$.  In the $\{\lambda_i\}_i$ space,  the vector $w=e_i-e_j$ is tangent to both constraints. Indeed, if we take a perturbation $\lambda_\epsilon=\lambda +\epsilon w$, then $G_1(\lambda_\epsilon)-G_1(\lambda)=0$ and  $G_2(\lambda_\epsilon)-G_2(\lambda)=\epsilon^2$. Since $\lambda$ is a maximizer of $F$ under the $G_i$ constraints,  we must have that the second derivative of $L$ with respect to a tangent perturbation at the maximum is non-positive.  By linearity:
\[
\left.\frac{\partial^2 L(\lambda+\epsilon w)}{\partial \epsilon^2}\right|_{\epsilon=0}=\left.\frac{\partial^2 F(\lambda+\epsilon w)}{\partial \epsilon^2}\right|_{\epsilon=0}-\alpha\left.\frac{\partial^2 G_1(\lambda+\epsilon w)}{\partial \epsilon^2}\right|_{\epsilon=0}-\beta\left.\frac{\partial^2 G_2(\lambda+\epsilon w)}{\partial \epsilon^2}\right|_{\epsilon=0}=w^{\mathrm{T}}\nabla^2 F w -2\beta\le 0.
\]
In the last step we have used the chain rule to express the second derivative of $F$ with respect to the perturbation $\epsilon$ as the contraction of the Hessian $(\nabla^2 F)_{ij}=A_{ij}$ with respect to the direction $w$ in which we are perturbing.  Now,  expanding $w^{\mathrm{T}}\nabla^2 F w$
\begin{equation}\label{eq:F_perturb}
w^{\mathrm{T}}\nabla^2 F w=A_{ii}-A_{ij}-A_{ji}+A_{jj}=\E_p[(p_i^2-p_ip_j-p_jp_i+p_j^2)\phi''(Z)]=\E_p[(p_i -p_j)^2 \phi''(Z)].
\end{equation}
Therefore,
\[
\E_p[(p_i -p_j)^2 \phi''(Z)]-2\beta\le0.
\]
Integrating again by parts: $\E_p[(p_i -p_j)^2 \phi''(Z)]=2 A_{ij}$ so
\begin{equation}\label{eq:exp_phi_1}
A_{ij}-\beta\le0.
\end{equation}
However,  evaluating \eqref{eq:split1} and  \eqref{eq:split2} for $i,k$ and $i,j,k$ gives
\[
\beta=A_{ik}\implies A_{ij}-\beta=(u-v)C_{ijk}>0,
\]
contradicting \eqref{eq:exp_phi_1} and hence $u$ is non-degenerate. The specific values of the eigenvalues $u,v$ are obtained directly from the constraints over $\{\lambda_i\}_i$. 

Now,  we deal with the non-regular case $(Z-t)_+^2$. We will proceed via convergence through convolution with regular functions. To this end, first let us define the concept of an approximation to the identity. This is defined as set of functions $\eta_\varepsilon$ built from a smooth function $\eta$ supported in $[-1,1]$ and such that
\[
\eta\ge0,\qquad \int dx\, \eta(x)=1, \qquad  \lim_{\varepsilon\to0} \eta_\varepsilon(x)=\delta(x)\quad  \text{with}\quad \eta_\varepsilon(x)= \frac1{\varepsilon}\eta(x/\varepsilon).
\]
This family always exists, and an example is given by $\eta(x)\propto \exp(-1/(1-\abs{x}^2))$ for $\abs{x}\le1$ and $0$ otherwise.  The crucial property is that for any function $g$, the convolution $g*\eta_\varepsilon$ is regular for all $\varepsilon$. Hence, we can extrapolate the conclusions on $(Z-t)_+^2$ by applying the previous results to
\[
\phi_\varepsilon(Z)=\int dx\, (x-t)_+^2\eta_\varepsilon(Z-x)+\varepsilon e^{Z},
\]
and take the limit $\varepsilon\to0$. To get the upper bound on $\E[(Z-t)_+^2]$, take the maximizing spectrum in \eqref{eq:max_spectrum}. Then, 
\[
Z=\frac{1}{\sqrt{ds}}p_1-\sqrt{\frac{s}{d}}\sum_{i=2}^d p_i=\frac{1}{\sqrt{ds}}-(1-p_1)\left(\sqrt{\frac{s}{d}}+\frac{1}{\sqrt{ds}}\right)=\frac{1}{\sqrt{ds}}-\sqrt{ds}(1-p_1).
\]
The component $p_1$ has density function $(d-1)(1-p_1)^{d-2}$,  so denoting $\delta\sqrt{ds}=1-t\sqrt{ds}\ge0$ and making the change of variables $1-p_1=q$, we get
\[
\E_p[(Z-t)_+^2]
 =(d-1)\int_0^{\min\{1,\delta/\sqrt{ds}\}}\left(\delta-q\sqrt{ds}\right)^2q^{d-2}\,dq
 \le(d-1)\int_0^{\delta/\sqrt{ds}}\left(\delta-q\sqrt{ds}\right)^2 q^{d-2}\,dq
 =\frac{2}{d(d+1)}\frac{\delta^{d+1}}{(\sqrt{ds})^{d-1}}
\]
\end{proof}

\subsection{Proof of inequality \eqref{eq:C-support}}
We first summarize the proof strategy. The idea is to define the relevant $u,j,k$ parameters in a smart way, perform the optimization over $a,b$ in the left-hand side (LHS) of \eqref{eq:scalar} after subtracting $uab+ja$, and then check it is bounded by $k$.  For instance, once $uab+ja$ is subtracted from \eqref{eq:scalar}, the resulting optimization over $a$ is direct and only a $b$-dependent optimization is left. To perform it, we take derivatives and analyse the change of signs in terms of $b$, showing that the optimal value is given when $b=b_0$.  Now we proceed with the detailed proof.

For any $0<a_0\le b_0\le1/2$, put $\xi=\left(a_0/K\right)^s$, $\zeta=\left(b_0/K\right)^s$, and define
\[
 u=(1-\xi)[1-(1+s)\zeta],\qquad
 j=sb_0(\zeta-\xi),\qquad k=sa_0b_0\xi(1-\zeta).
\]
We show that
\begin{equation}\label{eq:scalar}
ab\left[1-\left(\frac{a}{K}\right)^s\right]\left[1-\left(\frac{b}{K}\right)^s\right]
	\leq uab+ja+k, \qquad 0\le a,b\le1.
\end{equation}
The coefficients satisfy $u,j\ge0$ while $k>0$, as follows from $1<K<e/2$ and $(1+s)/(2K)^{s}\le1$. Indeed, $(1+s)/(2K)^{s}\le1$ is equivalent to
\[
 (1-d^{-2})^{d-1}\ge\frac d{d+1},
\]
which follows from $(1-d^{-2})^{d-1}\ge1-(d-1)/d^2\ge d/(d+1)$.  The next steps are based on a sequence of 1-variable maximizations over different functions.  
If $b=0$ the result is trivial.  Hence, consider $b>0$ and set $T=b(1-\left(b/K\right)^s)>0$, and $Q=T-ub-j$.  Now, subtracting $uab+ja$ from the LHS of \eqref{eq:scalar} gives 
\begin{equation}\label{eq:scalar_2}
\eqref{eq:scalar}\iff a\left[Q-T\left(\frac{a}{K}\right)^{s}\right]\le k.
\end{equation}
The maximization of the LHS over $a$ can now be done directly. Actually,  for $Q\le0$ it gives zero and the inequality holds trivially.  Otherwise the maximizer and the corresponding maximum are
\[
 a_*=K\left[\frac{Q}{(1+s)T}\right]^{1/s}\implies 
a_*\left[Q-T\left(\frac{a_*}{K}\right)^{s}\right]
=\frac{sK}{(1+s)^{(1+s)/s}}
\left(\frac{Q}{T^{1/(1+s)}}\right)^{(1+s)/s}.
\]
The rightmost expression is an increasing function of $r=Q/T^{1/(1+s)}$.  Therefore,  maximizing it is equivalent to maximize $r$ as a function of $b$.  We analyse the maximization by looking at the sign of the derivative $r'$:
\begin{equation}\label{eq:signs_derivatives}
r'=
\frac{(sT+j)T'-sub}
{(1+s)T^{(2+s)/(1+s)}}\implies\mathrm{sign}[r']= \mathrm{sign}[(sT+j)T'-sub]=\mathrm{sign}\left[\left(1-\left(\frac{b}{K}\right)^s+\frac{j}{sb}\right)\left(1-(1+s)\left(\frac{b}{K}\right)^s\right)-u\right],
\end{equation}
where in the last step we replaced the values of $T$ and $T'=1-(1+s)\left(b/K\right)^s$, and divided the expression by $sb>0$.  Thus, the behaviour with respect to $b$ coincides for all three expressions.  Now, notice that $T'$ is a decreasing function of $b$ and let us distinguish two cases based on the sign of $T'$.  For all values of $b$ such that $T'>0$,  both factors in the product of the rightmost expression in \eqref{eq:signs_derivatives} are positive and decreasing with $b$. The expression consequently decreases and vanishes at $b=b_0$. In addition, when $b$ is such that $T'\le0$, it is non-positive, so $r$ decreases. The maximum therefore occurs at $b_0$. There, $Q=(1+s)\xi T$, so $a_*=a_0$ and the maximum of the left-hand side in \eqref{eq:scalar_2} is exactly
$sa_0\xi T=sa_0b_0\xi(1-\zeta)=k$.

\section{Proof of Result~\ref{ResultHaar}}\label{AppHaarbound}
In this section, we complete the proof of Result \ref{ResultHaar} given in End Matter \ref{EMHaar}.  In particular, we construct a coefficient $\kappa_d(\alpha,\beta)$ such that every classical protocol with $m$ messages and detection rate $P$ satisfies the uniform bound
\begin{equation}\label{eq:D-result}
\E_x[(\expval{B}{x}-\alpha q-\beta)_+]=\int dx\,[(\expval{B}{x}-\alpha q-\beta)_+]\le\kappa_d(\alpha,\beta),
\end{equation}
where both $B$ and $q$ are defined for fixed $\lambda$ and $c$ by 
\begin{equation}\label{eq:D-response}
 q=\int dy\,\sum_{b=1}^d p_B(b\mid y, \lambda, c),\qquad
 B=\int dy\,\sum_{b=1}^d  p_B(b\mid y, \lambda, c)       \left(\ketbra{y_b}-\frac{\id}{d}\right).
\end{equation}
Here, we are considering a Haar-random pure state $x\in\mathbb C^d$ and a Haar-random orthonormal basis $y=(y_1,\ldots,y_d)$. Bob's outcomes are $b=1,\ldots,d$ and a no-detection outcome $\varnothing$. In this context, we also recall that 
\begin{equation}
S=\int dx\,dy\sum_{b=1}^d\left(|\langle x|y_b\rangle|^2-\frac1d\right)p(b|x,y),\qquad
 P=\int dx\,dy\sum_{b=1}^d p(b|x,y).
\end{equation}
Throughout this appendix $\|A\|_2=\sqrt{\tr(A^\dagger A)}$ denotes the Hilbert--Schmidt norm, $d\ge3$ and we write 
\begin{equation}
 (z)_+=\max\{z,0\},\qquad s=\frac1{d-1},\qquad
 K=\frac12\left(1+\frac1d\right)^d.
\end{equation}
In particular, $1<K<e/2$.  In order to construct the bound in \eqref{eq:D-result},  we rely on two spectral bounds over $B$. These bounds are given by the following Lemma
\begin{lemma}\label{lem:Bob_spec}
Let $B$ be given as in Eq~\eqref{eq:D-response}, then it holds
\begin{equation}
\lambda_{\max}(B)\le L(q)\equiv\min_{1/d\leq\tau\leq1}
 \left\{q\left(\tau-\frac1d\right)+
 \sum_{k=1}^d\frac{(-1)^{k+1}}{kd}\binom dk(1-k\tau)_+^d\right\},
\end{equation}
and 
\begin{equation}
 \|B\|_2\le R(q)\equiv \frac{q}{\sqrt{ds}}\left[1-\left(\frac{q}{dK}\right)^s\right],\qquad 0\le q\le1.
\end{equation}
\end{lemma}
The proof of this Lemma is detailed in \ref{AppBob_Spectral_Cons}. We now state the main result to be proven
\begin{result}\label{result3_appendix}
Following the notation introduced in Lemma \ref{lem:Bob_spec},  let us define
\begin{equation}\label{eq:ell_ab}
\ell=\max\left\{\frac{R(q)}{\sqrt2},L(q) \right\},\qquad a=\frac{-\ell+\sqrt{(d-2)[(d-1)R(q)^2-d\ell^2]}}{d-1},
 \qquad b=-\frac{\ell+a}{d-2},
\end{equation}
and
\begin{equation} \label{eq:U}
 U(q;t)=\frac{K(\ell-t)_+^d}{d(\ell-a)(\ell-b)^{d-2}},\qquad U(0;t)=(-t)_+.
\end{equation}
The coefficient
\begin{equation}
 \kappa_d(\alpha,\beta)\equiv\sup_{0\le q\le1}
 U(q;\alpha q+\beta),\qquad \alpha,\beta\ge0,
 \label{eq:kappa}
\end{equation}
satisfies Eq.~\eqref{eq:D-result} for every response of Bob and hence gives
$S_C\leq\alpha P_C+\beta+m\kappa_d(\alpha,\beta)$.
\end{result}
We split the proof into two parts. In the first one, we derive the spectral constraints over Bob's response given by Lemma \ref{lem:Bob_spec}, while in the second part we obtain the expression of $U(q;t)$.

\subsection{Proof of Lemma \ref{lem:Bob_spec}}\label{AppBob_Spectral_Cons}
\paragraph{Largest eigenvalue.}
For any unit vector $z$, adding and subtracting any parameter $\tau\in[1/d,1]$ gives
\begin{equation}\label{eq:D-rayleigh}
\begin{aligned}
 \expval{B}{z}&=q(\tau-1/d)
 +\int dy\,\sum_{b=1}^d p_B(b\mid y, \lambda, c)\left(|\braket{z}{y_b}|^2-\tau\right)\\
&\le q(\tau-1/d)
 +\int dy\,\left(\max_b|\braket{z}{y_b}|^2-\tau\right)_+= q(\tau-1/d)+\E_y[(V-\tau)_+].
 \end{aligned}
\end{equation}
Here, $V$ refers to the random variable of the largest squared coefficient with respect to a Haar-random basis. Let us compute $\E_y[(V-\tau)_+]$.  We use the following definition of the expected value, which applies for any positive variable $V$:
\begin{equation}\label{eq:expval_def}
\E_y[(V-\tau)_+]=\int_{\tau}^1 dt\Pr(V>t).
\end{equation}
This equality follows directly by the definition $\E_y[(V-\tau)_+]=\int_\tau^{1} dt\, (t-\tau) f_V(t)$, with $f_V(t)$ the $V$-probability density, and integration by parts. Hence, we restrict to compute $\Pr(V>t)$. To this end,  we notice that the joint distribution of all squared overlaps, $(c_1,\dots,c_d)$ with $c_b=\abs{\braket{z}{y_b}}^2$ and $y_b$ Haar-random, follows a uniform distribution over the unit simplex.  Moreover,  the distribution of any $k$-component marginal $I_k=(c_{b_1},c_{b_2},\dots,c_{b_k})$ is well-known and independent of the specific choice of $\{b_i\}_i$ \cite{Zyczkowski:2001fsr}.  Therefore, applying the inclusion-exclusion principle and $\Pr(I_k>t)=(1-kt)_+^{d-1}$:
\[
\begin{aligned}
\Pr(V>t)=\Pr(\exists b : |\braket{z}{y_b}|^2>t)&=\sum_{k=1}^d (-1)^{k+1}\binom{d}{k}\Pr(|\braket{z}{y_{b_1}}|^2>t,\dots, |\braket{z}{y_{b_k}}|^2>t)\\
&=\sum_{k=1}^d (-1)^{k+1}\binom{d}{k} \Pr(I_k>t)=\sum_{k=1}^d(-1)^{k+1}\binom dk(1-kt)_+^{d-1}.
\end{aligned}
\]
Integrating this expression in \eqref{eq:expval_def} therefore gives
\begin{equation}\label{eq:D-spacing}
\E_y[(V-\tau)_+]=\sum_{k=1}^d\frac{(-1)^{k+1}}{kd}\binom dk(1-k\tau)_+^d.
\end{equation}
Minimizing \eqref{eq:D-rayleigh} over all possible $\tau$ yields the bound
\begin{equation}\label{eq:D-spectral-cap}
\lambda_{\max}(B)\le L(q)\equiv\min_{1/d\leq\tau\leq1}
 \left\{q\left(\tau-\frac1d\right)+
 \sum_{k=1}^d\frac{(-1)^{k+1}}{kd}\binom dk(1-k\tau)_+^d\right\}.
\end{equation}
Any fixed $\tau$ also supplies a valid upper bound. Moreover, some particular cases for values of $q$ are 
$L(0)=0$ and $L(1)=(H_d-1)/d$, where $H_d=\sum_{k=1}^d1/k$ is the harmonic sum. The latter follows from $(V-\tau)_+ +\tau=V+(\tau-V)_+$, so
\[
\begin{aligned}
L(1)+\frac1d&=\min_{1/d\leq\tau\leq1}\E_y[(V-\tau)_+ +\tau]=\E_y[V] +\min_{1/d\leq\tau\leq1}\E_y[(\tau-V)_+]\\
&=\E_y[V]=\int_{0}^1 dt\Pr(V>t)=\frac{1}{d}\sum_{k=1}^d\binom dk \frac{(-1)^{k+1}}{k}= \frac{H_d}{d}.
\end{aligned}
\]
In the step from the first to second line we have used that the minimum is achieved at $\tau=1/d\le V$, while for the last step we have directly applied one of the definitions of $H_d$.
\paragraph{Hilbert--Schmidt norm.}
This section follows directly from Eq.~\eqref{eq:C-norm}.  Indeed,  for $0\le f\le1$, define 
\begin{equation}
 T_f=\int dx\,f(x)\left(|x\rangle\langle x|-\frac{\openone}{d}\right),\qquad a_f=\int dx\,f(x).
\end{equation}
Then, Eq.~\eqref{eq:C-norm} implies
\[
\|T_f\|_2\le  \frac{a_f}{\sqrt{ds}}\left[1-\left(\frac{a_f}{K}\right)^s\right].
\]
Following the same notation as in Appendix \ref{AppSimpleBound}, we recall that for fixed $\lambda$ and $c$,
\begin{equation}
 g(z)=\frac1d\sum_{b=1}^d\E_y[p_B(b\mid y, \lambda, c)\mid y_b=z],\qquad  0\le g\le1,\qquad a_g=\int dz\,g(z).
\end{equation}
Identifying $a_g=q/d$ and $T_g=B/d $ gives
\begin{equation}
 \|B\|_2\le R(q)\equiv \frac{q}{\sqrt{ds}}\left[1-\left(\frac{q}{dK}\right)^s\right],\qquad 0\le q\le1.
 \label{eq:new-radius}
\end{equation}

\subsection{Proof of the Haar estimate}

The final goal is to find the bound in \eqref{eq:D-result}. We notice that the LHS of that equation corresponds to $\E_x[(Z-t)_+]$ where $Z=\expval{B}{x}$ and $t=\alpha q+\beta$. Therefore, we focus on obtaining a general bound over a term of the form $\E_x[(Z-t)_+]$, where we let $t$ be a free parameter.  We proceed
in different steps, the first two mimic the reasoning in Lemma \ref{lem:spectral}: for an auxiliary variable $u$, we determine the spectrum maximizing $\E_x[(Z-u)_+^2]$ under the constraints in Lemma \ref{lem:Bob_spec} and we bound $\E_x[(Z-u)_+^2]$ for that spectrum; then in a final step we bound $(Z-t)_+$ by a suitable multiple of $(Z-u)_+^2$.
The auxiliary $u$ will be chosen in the last step.

\textit{Admissible spectral constraints.---}
Let us specify the spectral constraints over $Z=\expval{B}{x}$ that we will take into account to maximize it. Write $R=R(q)$ and $L=L(q)$, and assume that $q>0$.
Each squared overlap $\abs{\braket{z}{y_b}}^2$ has tail probability $\Pr[\abs{\braket{z}{y_b}}^2>t]=(1-t)^{d-1}$. Thus, using the subadditivity of probabilities and the definition \eqref{eq:expval_def}
\[
 \Pr(V>t)=\Pr[\exists b : |\braket{z}{y_b}|^2>t]\le\sum_{b=1}^d \Pr[\abs{\braket{z}{y_b}}^2>t]= d(1-t)^{d-1}\implies
 \E_y[(V-\tau)_+]=\int_\tau^1\Pr(V>t)\,dt\leq(1-\tau)^d.
\]
Applying this bound on the right-hand side of Eq.~\eqref{eq:D-rayleigh} (consequently on the second term of \eqref{eq:D-spectral-cap}) and choosing $\tau=1-(q/d)^s\in[1/d,1]$ yield
\begin{equation}\label{eq:new-cap-range}
 L\leq\frac{q}{ds}\left[1-\left(\frac{q}{d}\right)^s\right]
 <\frac{q}{ds}\left[1-\left(\frac{q}{dK}\right)^s\right]
 =\frac{R}{\sqrt{ds}}.
\end{equation}
In the last inequality we used that $K>1$. Notice that the choice of $\tau$ is admissible because
$(1-1/d)^{d-1}\geq1/d\geq q/d$ since $(1+x)^r\ge 1+rx$ for all $r\ge1$ and $x\ge-1$.
Thus, for the value of $\ell$ taken in $\eqref{eq:ell_ab}$, it holds that $R/\sqrt2\leq\ell<R/\sqrt{ds}$ while
$\lambda_{\max}(B)\leq L\leq\ell$.
Raising the eigenvalue bound from $L$ to $\ell$ preserves validity:
it enlarges the set over which we maximize. The particular choice
$\ell\geq R/\sqrt2$ ensures that at most one eigenvalue can attain
this bound, as we will prove later on. 
We now focus on bounding $\E_x[(Z-u)_+^2]$ for any Hermitian $B$ such that
$\tr (B)=0$, $\|B\|_2\leq R$, $\lambda_{\max}(B)\leq\ell$.

\textit{The maximizing spectrum.---}
We work directly with smooth functions $\phi(Z)$ such that $\phi''>0$ and $\phi'''>0$, and by following a similar strategy as the one in the proof of Lemma \ref{lem:spectral}, we extend the results to $(Z-u)_+^2$.  Indeed,  for fixed $u\in\mathbb R$,  we smooth $(Z-u)_+^2$ by convoluting it with a
nonnegative smooth approximate identity (see the discussion by the end of Appendix  \ref{App_Proof_Norm_Ineq}) and add $\varepsilon e^Z$.
The resulting functions converge uniformly in $[-R,R]$ to $(Z-u)_+^2$ when $\varepsilon\to0$,  and hence all results derived for $\phi(Z)$ apply to $(Z-u)_+^2$.

Now,  notice that $Z=\sum_i\lambda_i p_i$ where $p$ is uniform on the simplex, and define
\[
 F(\lambda)=\E\left[\phi\!\left(\sum_i\lambda_i p_i\right)\right],\quad \text{s.t. } \quad
 \sum_i\lambda_i=0,\quad \sum_i\lambda_i^2\leq R^2,
 \quad \lambda_i\leq\ell.
\]
This feasible set is compact and nonempty, so a maximizing spectrum exists. The idea is to show that this maximizer saturates both the $\ell$ and $R$ constraints. The key feature in the following reasoning is to use the strict convexity of $F$ along the nonzero direction $v=e_i-e_j$:
\[
 \frac{d^2}{d\epsilon^2}F(\lambda+\epsilon v)
 =\E_p\!\left[(p_i-p_j)^2
 \phi''\!\left(\sum_i\lambda_i p_i+\epsilon v\cdot p\right)\right]>0.
\]
The first equality is given by the same derivation carried out in \eqref{eq:F_perturb}, while the last step follows from $\phi''>0$.  Consequently, if small perturbations in both $i,j$ directions remain feasible, the initial point cannot be a maximum, since for a maximum should hold $d^2 F/d \epsilon^2\le 0$.  Let us obtain the maximizing spectrum in three steps:

\textit{Step 1: the largest eigenvalue attains $\ell$.---}
We proceed with a proof by contradiction.  Suppose that all eigenvalues of a maximizer are
strictly below $\ell$, i.e. $\lambda_i<\ell$. There are two possibilities for its norm and we will check that both cases give a contradiction.

If $\sum_i\lambda_i^2<R^2$, change two eigenvalues $i,j$ by $+\epsilon$
and $-\epsilon$, i.e. perturb the spectrum by $\epsilon v$. The trace remains unchanged.  Besides, since both inequalities
are strict, sufficiently small positive and negative $\epsilon$ preserve
the norm bound and all eigenvalue bounds. This contradicts strict convexity.

If $\sum_i\lambda_i^2=R^2$,  since every sufficiently close spectrum fulfilling the constraints is still below $\ell$ by assumption, the maximizer is a local maximum of the
problem treated in Appendix \ref{AppSimpleBound}.  
Applying the local optimality argument in the proof of Lemma \ref{lem:spectral} (after rescaling the spectrum by $R$) gives
\[
 \left(\frac{R}{\sqrt{ds}},
 -R\sqrt{\frac{s}{d}},\ldots,-R\sqrt{\frac{s}{d}}\right).
\]
However, the largest eigenvalue exceeds $\ell$ by Eq.~\eqref{eq:new-cap-range},
a contradiction. 

\textit{Step 2: the norm attains $R$.---}
First, we recall that at most one eigenvalue can equal $\ell$. Indeed, two such eigenvalues would contribute $2\ell^2\geq R^2$ to the squared norm, while the
remaining eigenvalues must sum to $-2\ell\ne0$, and hence also contribute positively: $\sum_i\lambda_i^2>2\ell^2\geq R^2$. This is impossible by hypothesis.

Thus all remaining eigenvalues lie strictly below $\ell$. If $\sum_i\lambda_i^2<R^2$, keep $\lambda_1=\ell$ fixed and change two of the remaining eigenvalues oppositely. There are at least two such coordinates because $d\geq3$. Both signs of a sufficiently small perturbation are feasible, again contradicting strict convexity. It follows that $\sum_i\lambda_i^2=R^2$.

\textit{Step 3: Lemma \ref{lem:spectral} determines the remaining eigenvalues.---}
The free coordinates now satisfy the equality constraints
\[
 \sum_{i=2}^d\lambda_i=-\ell,\qquad
 \sum_{i=2}^d\lambda_i^2=R^2-\ell^2.
\]
Moreover,  by \eqref{eq:new-cap-range}, \(R^2-\ell^2>\ell^2/(d-1)\), so the remaining eigenvalues cannot all coincide. We can now apply precisely the argument of Lemma \ref{lem:spectral} to these
coordinates. In addition to $\ell$, there are consequently two free levels, with the upper one simple:
\begin{equation}\label{eq:spectrum_best}
 (\lambda_1,\ldots,\lambda_d)=(\ell,a,b,\ldots,b),\qquad b<a<\ell.
\end{equation}

In every dimension, solving the null-trace $\sum_i\lambda_i=0$ and squared norm $\sum_i\lambda_i^2= R^2$ constraints,  gives the values of $(a,b)$ in Eq.~\eqref{eq:ell_ab}.

\textit{Haar-bounds over $\E_x[(Z-u)_+^2]$ and $\E_x[(Z-t)_+]$.---}
We start bounding the squared expectation. For the maximizing spectrum, let us consider the random vector over the $p$-simplex given by $(p_1,p_2,\sum_{i=3}^d p_i)=(p_1,p_2,w)$, where we have defined $w$ to be the total $p$-simplex weight on the $d-2$
copies of $b$. Its marginal density is
$(d-1)(d-2)w^{d-3}(1-w)$. Conditional on $w$, we can parametrize $p_1=(1-w)v$, $p_2=(1-w)(1-v)$ with $v$ uniform on $[0,1]$.
Then, direct substitution of \eqref{eq:spectrum_best} in $Z=\sum_i p_i \lambda_i$ gives
\[
 Z=bw+(1-w)\bigl[a+(\ell-a)v\bigr].
\]
We proceed now with 1-variable integrations over $(Z-u)_+^2$ as done in Appendix \ref{App_Proof_Norm_Ineq}.  First,  integrating $v$ using the antiderivative
$(Z-u)_+^3/[3(1-w)(\ell-a)]$ leads to
\[
 \E_p[(Z-u)_+^2\mid w]=
 \frac{(\ell-(\ell-b)w-u)_+^3-(a-(a-b)w-u)_+^3}
 {3(1-w)(\ell-a)}\leq\frac{(\ell-(\ell-b)w-u)_+^3}
 {3(1-w)(\ell-a)}
\]
where in the last step we completely remove the subtracting term. For $u<\ell$, the same interval extension and beta integration used by the end of Appendix \ref{App_Proof_Norm_Ineq} give
\begin{align}
 \E_p[(Z-u)_+^2]
 &\leq\frac{(d-1)(d-2)}{3(\ell-a)}
 \int_0^{(\ell-u)/(\ell-b)}
 w^{d-3}[\ell-u-(\ell-b)w]^3\,dw\nonumber\\
 &=\frac{2(\ell-u)^{d+1}}
 {d(d+1)(\ell-a)(\ell-b)^{d-2}},
 \label{eq:new-square}
\end{align}
where in the last step we have made the change of variable $w=(\ell-u)v/(\ell-b)$ and
\[
 \int_0^1 v^{d-3}(1-v)^3\,dv
 =\frac{6}{(d-2)(d-1)d(d+1)}.
\]
For $u\geq\ell$ the expectation value vanishes. Now,  let us move to $\E_x[(Z-t)_+]$. For $u<t$, the inequality
\[
 (Z-t)_+\leq\frac{(Z-u)_+^2}{4(t-u)}
\]
follows from $0\le[(Z-t)-(t-u)]^2=[(Z-t)+(t-u)]^2-4(Z-t)(t-u)=(Z-u)^2-4(Z-t)(t-u)$ when $Z>t$ and is trivial otherwise. To choose $u$, we minimize the upper-bound obtained when combining this majorant with Eq.~\eqref{eq:new-square}, whose dependence on $u$ reduces to $(\ell-u)^{d+1}/(t-u)$. Actually, we minimize its logarithm for simplicity, which for $t<\ell$ gives $u=t-(\ell-t)/d$. For this choice, using $K=\tfrac12(1+1/d)^d$ gives
\begin{equation}\label{eq:new-haar}
\left.\begin{array}{cc}
 t-u=&(\ell-t)/d\\
 \ell-u=&\left(1+1/d\right)(\ell-t) 
\end{array}\right\} \implies \E_x[(Z-t)_+]\leq
 \frac{K(\ell-t)^d}{d(\ell-a)(\ell-b)^{d-2}}
 =U(q;t).
\end{equation}
For $t\geq\ell$ $\E_x[(Z-t)_+]$ is directly zero. If $q=0$,  then $B=0$ and the convention in Eq.~\eqref{eq:U} applies. Finally, recovering $t=\alpha q +\beta$ and taking the supremum over $q$ proves Eq.~\eqref{eq:D-result}, and the End Matter \ref{EMHaar} argument gives $S_C\leq\alpha P_C+\beta+m\kappa_d(\alpha,\beta)$.

\subsection{Numerical evaluation of $\kappa_d$}

To rigorously account for the continuous optimisation over $q$ in Eq~\eqref{eq:kappa}, we partition $[0,1]$ into intervals $[q_i,q_{i+1}]$. Simply evaluating the objective at the endpoints of these intervals may underestimate the true maximum and thus invalidate the classical bound. Instead, we derive a bound that holds uniformly over each interval by simultaneously giving Bob the weakest spectral constraints and the smallest penalty permitted within that interval.

Specifically, since both $L(q)$ and $R(q)$ are nondecreasing, every response with $q\in[q_i,q_{i+1}]$ satisfies the spectral constraints of Lemma~\ref{lem:Bob_spec} evaluated at the upper endpoint $q_{i+1}$. On the other hand, the penalty $\alpha q+\beta$ is smallest at the lower endpoint $q_i$. Combining these two relaxations and applying the Haar estimate derived above gives
\begin{equation}
\E_x[(\bra{x}B\ket{x}-\alpha q-\beta)_+]\leq U(q_{i+1};\alpha q_i+\beta)
\end{equation}
for every $q\in[q_i,q_{i+1}]$. Taking the largest bound over all intervals, we can therefore replace $\kappa_d(\alpha,\beta)$ in Result~\ref{ResultHaar} by the valid coefficient
\begin{equation}
\overline{\kappa}_d(\alpha,\beta)=\max_i U(q_{i+1};\alpha q_i+\beta).
\end{equation}
By continuity, this coefficient converges to $\kappa_d(\alpha,\beta)$ as the maximum interval length tends to zero. Thus, any finite partition yields a valid classical bound, which can be systematically refined to the desired precision.

\section{Asymptotic scaling of Result~\ref{ResultHaar}}
\label{AppHaarAsymptotics}

We show that for any fixed visibility $v>0$ and detection efficiency $\eta>0$, if we denote 
\begin{equation}\label{eq:SP_quantum}
S_Q=\frac{\eta v(d-1)}{d(d+1)},\qquad P_Q=\eta,\qquad s=\frac1{d-1},\qquad K=\frac12\left(1+\frac1d\right)^d,
\end{equation}
then it holds
\begin{result}[Classical communication with losses]
Any exact classical simulation of \eqref{eq:SP_quantum} using at most $m$ messages satisfies
\begin{equation}\label{eq:alphabet}
m\ge\frac{\eta v d}{2K(d+1)\log(Kd)}
\exp\!\left[\frac{v d(d-1)}
{2(d+1)\log(2Kd/\eta)}\right].
\end{equation}
In particular, for fixed $v,\eta>0$ and $d\to\infty$,
\begin{equation}\label{eq:asymploss}
\log m\ge\left(\frac{v}{2}-o(1)\right)\frac d{\log d},
\end{equation}
where $o(1)$ refers to a term tending to $0$ when $d\to\infty$
\end{result}
The certification in the main text comes from further applying $K<e/2$. We proceed by first bounding the value of
\begin{equation}\label{eq:param_AppE}
U(q;t)=\frac{K(\ell-t)_+^d}{d(\ell-a)(\ell-b)^{d-1}}, \quad \text{with} \quad a=\frac{-\ell+\sqrt{(d-2)[(d-1)R(q)^2-d\ell^2]}}{d-1},\quad b=-\frac{\ell+a}{d-2},
\end{equation}
and $R, \ell$ given in Result \ref{result3_appendix}. Then, we select values of $\alpha$ and $ \beta$ to match the desired super-polynomial behaviour.

\subsection{A bound on $U(q;t)$}
The lower bound $R/\sqrt2\le \ell$ proved in Appendix \ref{AppHaarbound} implies
\[
\frac a\ell\le\frac{d-3}{d-1}, \quad b\leq0.
\]
Indeed,  on the one hand  it is sufficient to notice that $R^2/\ell^2\le2$ upper-bounds the square root in the definition of $a$ by $\ell(d-2)$, from which it follows $a\le \ell (d-3)/(d-1)$. On the other hand, since $a\ge -l/(d-1)$ by removing the square root, then $a+\ell\ge \ell(d-2)/(d-1)>0$.  Hence, it holds that
\begin{equation}\label{eq:denominator}
(\ell-a)(\ell-b)^{d-2}=\ell\left(1-\frac{a}{\ell}\right)(\ell-b)^{d-2}\ge\frac{2\ell}{d-1}\ell^{d-2}=2s\ell^{d-1}.
\end{equation}
Combining \eqref{eq:denominator} with the definition of $U(q;t)$ in \eqref{eq:param_AppE} and $(1-z)_+\le e^{-z}$ yields
\begin{equation}
U(q;t)\le\frac{K\ell}{2ds}\exp\!\left(-\frac{dt}{\ell}\right).
\end{equation}
Moreover, from the bound $\ell<R/\sqrt{ds}$, the definition of $R$,  and the identity $1-e^{-x}\le x$ we get
\begin{equation}\label{eq:env}
\ell\le\frac{q\log(Kd/q)}d\le\frac{\log(Kd)}d\implies U(q;t)\le\frac{K\log(Kd)}{2d^2s}\exp\!\left(-\frac{dt}{\ell}\right),
\end{equation}
where in the last inequality bounding $\ell$ we used that the function $q\log(Kd/q)$ is increasing in $q\in(0,1]$ when $d\geq3$.

\subsection{Choice of the parameters and asymptotic behavior}
Let us fix in what follows the parameters $(\alpha, \beta)$ directly in terms of the quantum scores in \eqref{eq:SP_quantum} by:
\begin{equation}\label{eq:choice}
\alpha=\frac{S_Q}{2\eta},
\qquad \beta=\frac{S_Q}{4}.
\end{equation}
We will bound the exponent in \eqref{eq:env} for this choice. First, notice that we can refine the bound over $\ell$ in \eqref{eq:env}. To see this,  we multiply and divide by $\alpha/\beta$:
\begin{equation}\label{eq:ellbound}
\ell\le\frac{q\log(Kd/q)}d=\frac1d\left(q\log(Kd\frac{\alpha}{\beta})+q\log(\frac{\beta}{\alpha q})\right),
\end{equation}
and bound the second term using that the function $f(q)= q\log(p/q)$ for $q>0$ attains its maximum at $q=p/e$. Hence,  evaluating that maximum for $p=\beta/\alpha$:
\begin{equation}
\ell\le\frac1d\left(q\log(Kd\frac{\alpha}{\beta})+\frac{\beta}{\alpha}\frac1e\right)
\end{equation}
Now,  since $\eta\le1$ and $d\ge 3$,  we notice that from the definition of $(\alpha, \beta)$ we can upper bound $1/e$:
\[
\log\left( Kd\frac{\alpha}{\beta}\right)
=\log\left(\frac{2Kd}\eta\right)
\ge\log\left(\frac{64}{9}\right)>\frac1e,
\]
so 
\begin{equation}
\ell\le\frac1d\left(q+\frac{\beta}{\alpha}\right)\log(Kd\frac{\alpha}{\beta})\implies\frac{\alpha q+\beta}{\ell}=\alpha\frac{ q+\beta/\alpha}{\ell}\ge\frac{\alpha d}{\log(Kd\alpha/\beta)} .\label{eq:logestimate}
\end{equation}
Substitution of the $q$-independent bound \eqref{eq:logestimate} into \eqref{eq:env} with $t=\alpha q+\beta$ gives
\begin{equation}\label{eq:kappa_E}
\kappa_d(\alpha,\beta)\le\frac{K\log(Kd)}{2d^2s}
\exp\!\left[-\frac{\alpha d^2}{\log(Kd\alpha/\beta)}\right].
\end{equation}
Comparing the classical bound and the quantum value under the choice \eqref{eq:choice},
\[
S_C-\alpha P_C-\beta\leq m \kappa_d(\alpha,\beta), \quad S_Q-\alpha P_Q-\beta=\frac{S_Q}{4},
\]
implies the certification:
\[
m\ge \frac{S_Q}{4\kappa_d(\alpha,\beta)}.
\]
Applying now the bound \eqref{eq:kappa_E}, for the values in \eqref{eq:SP_quantum} and \eqref{eq:choice}, proves 
\begin{equation}\label{eq:m_asympt}
m\ge\frac{\eta v}{2K}\frac{d}{d+1}\frac{1}{\log(Kd)}
\exp\!\left[\frac{v}{2}\frac{d(d-1)}
{(d+1)}\frac1{\log(2Kd/\eta)}\right].
\end{equation}
which coincides with \eqref{eq:alphabet}. Finally,  since $K\to e/2$, for fixed $\eta>0$ we get that as $d\to\infty$
\[
\log(Kd)=\log d+O(1),\qquad
\log(2Kd/\eta)=\log d+O_\eta(1).
\]
Here,  $O(1)$ corresponds to a bounded term when $d\to\infty$ and $O_\eta(1)$ refers to a bounded term dependent on $\eta$. Taking logarithms in \eqref{eq:m_asympt} and applying the large-$d$ limit gives
\begin{equation}\label{eq:m_asymp_log}
\log(m)\ge \left(\frac{v}{2}-o(1)\right)\frac{d}{\log d}+O_{v,\eta}(\log\log d).
\end{equation}
This is, the leading contribution claimed in \eqref{eq:asymploss} and a sub-leading contribution from the exponential prefactor that goes as $O_{v,\eta}(\log\log d)$.

\section{Simplified Result~\ref{ResultHaar} under fair sampling}\label{AppSimplifiedHaar}

In this section, we provide the derivation of the classical alphabet size when assuming fair sampling, i.e.  $\eta=1$.  Under this hypothesis,
\begin{equation}\label{eq:fairquantum}
P_Q=1,\qquad S_Q=\frac{v(d-1)}{d(d+1)}.
\end{equation}
We follow the notation established in \eqref{eq:C-constants} for $s$ and $K$. Moreover, we will see we can work with $q=1$, so 
\begin{equation}\label{eq:harmonic}
R=\frac1{\sqrt{ds}}[1-(dK)^{-s}],\qquad
L=\frac{H_d-1}{d},\qquad \ell=\max\left\{\frac{R}{\sqrt{2}},L\right\},\qquad H_d=\sum_{k=1}^d\frac1k,
\end{equation}
and prove optimality for the to-be-fixed values of the parameters $(\alpha, \beta)$ under this choice.  Using the values of $(a,b)$ in \eqref{eq:ell_ab}, we define the coefficient
\begin{equation}\label{eq:coefficient}
C_d=\left(\frac{d-1}{d}\right)^{d-1}
\frac{(\ell-a)(\ell-b)^{d-2}}{K\ell^{d-1}}, \quad \text{with} \quad a=\frac{-\ell+\sqrt{(d-2)[(d-1)R^2-d\ell^2]}}{d-1}, \quad b=-\frac{\ell+a}{d-2}.
\end{equation}
We now prove the following result.

\begin{result}[Classical communication under fair sampling]
For $d\ge3$ and $m\ge2$, the classical score satisfies
\begin{equation}\label{eq:F-score}
S_C\le\ell\left[1-(C_d/m)^{s}\right].
\end{equation}
Consequently,  any classical simulation of \eqref{eq:fairquantum} requires
\begin{equation}\label{eq:fairalphabet}
m\ge C_d\left(1-\frac{S_Q}{\ell}\right)^{-(d-1)},
\end{equation}
which is well-defined since $
S_Q<\frac{d-1}{d^2}\leq\frac{H_d-1}{d}\leq\ell$.  For sufficiently large $d$, $\ell=(H_d-1)/d$ and the certification becomes
\begin{equation}\label{eq:harmonicalphabet}
m\ge C_d\left[1-\frac{v(d-1)}{(d+1)(H_d-1)}\right]^{-(d-1)}.
\end{equation}
Moreover, asymptotically in $d$, the coefficient $ C_d\to2/e$ and
\begin{equation}\label{eq:harmonic_asympt}
\log(m)\ge (v+o(1))\frac{d}{\log(d)}.
\end{equation}
\end{result}
We divide the proof into two parts. In the first one we derive the bounds \eqref{eq:F-score} and \eqref{eq:fairalphabet}, while in the second one we study the asymptotic limit \eqref{eq:harmonicalphabet}.

\subsection{Optimization of the classical bound for $P_C=1$}
Since $P_C=1$, the identity
\[
1-P_C=\int d\lambda\,p(\lambda)\sum_c a_c(1-q_c)=0,\quad \text{with}\quad
a_c=\int dx\, p_A(c|x,\lambda),
\]
holds, and the nonnegativity of its integrand implies $q_c=1$ for every used message, almost surely.
Thus, we are allowed to use \eqref{eq:harmonic} and the threshold $\alpha q_c+\beta=\alpha+\beta$. Hence, we can encode the whole parameter dependence in a single quantity $\tilde\beta=\alpha+\beta$. For simplicity in notation, we omit the tilde and work with $\beta$, i.e.  as if $\alpha=0$. Therefore,  using $U(1;\beta)$ in the derivation of the bound over $S_\lambda$ in the End Matter \ref{EMHaar} and averaging over $\lambda$ gives 
\begin{equation}\label{eq:betaobjective}
S_C\le\beta+\frac{mK(\ell-\beta)_+^d}{d(\ell-a)(\ell-b)^{d-2}},\qquad\beta\ge0.
\end{equation}
Consider first that $\beta\le \ell$, then direct differentiation with respect to $\beta$ gives the minimizing choice
\begin{equation}\label{eq:betaopt}
\beta_m=\ell-\left[\frac{(\ell-a)(\ell-b)^{d-2}}{mK}\right]^{s}.
\end{equation}
To verify $\beta_m\ge0$, note that the $d-1$ positive factors in the product
$(\ell-a)(\ell-b)^{d-2}$ sum up to $d\ell$, because by definition
$a+(d-2)b=-\ell$. The arithmetic--geometric mean inequality therefore gives
\[
\left[(\ell-a)(\ell-b)^{d-2}\right]^{s}\le \frac{d\ell}{d-1}\implies
\frac{(\ell-a)(\ell-b)^{d-2}}{\ell^{d-1}}
\le\left(\frac d{d-1}\right)^{d-1}
<\left(1+\frac1d\right)^d=2K\le mK.
\]
Hence \eqref{eq:betaopt} lies in $[0,\ell]$. The objective in \eqref{eq:betaobjective}
is convex, so this stationary point obtained for $\beta\le \ell$ is actually a global minimum.
Evaluated in $\beta_m$,  the second term of  \eqref{eq:betaobjective} equals $(\ell-\beta_m)/d$. Using \eqref{eq:coefficient}:
\[
S_C\le \ell-\left[\frac{(\ell-a)(\ell-b)^{d-2}}{mK}\right]^{s}+\frac{1}{d}\left[\frac{(\ell-a)(\ell-b)^{d-2}}{mK}\right]^{s}=\ell\left(1-\frac{d-1}{d}\left[\frac{(\ell-a)(\ell-b)^{d-2}}{mK\ell^{d-1}}\right]^{s}\right)=\ell\left[1-(C_d/m)^{s}\right].
\]
This proves \eqref{eq:F-score}, and comparison with $S_Q$ proves
\eqref{eq:fairalphabet}. 

\subsection{Asymptotic behavior}
For large dimensions,  \eqref{eq:harmonic} gives the asymptotic scaling of both $R$ and $L$:
\[
R=\frac{1-e^{-s\log(dK)}}{\sqrt{ds}}=\frac{s\log(dK)(1+o(1))}{\sqrt{ds}}=\frac{\log(dK)}{\sqrt{d(d-1)}}(1+o(1))=\frac{\log(dK)}{d}(1+o(1)),\quad  L=\frac{\log d+O(1)}d.
\]
Here, $o(1)$ refers to a term tending to $0$ when $d\to\infty$, while $O(1)$ corresponds to a bounded term when $d\to\infty$. Thus $R/L\to1<\sqrt2$, and $\ell=\max\{R/\sqrt2,L\}=L$ for sufficiently large $d$.
Substituting \eqref{eq:fairquantum} and \eqref{eq:harmonic} into \eqref{eq:fairalphabet} gives \eqref{eq:harmonicalphabet}.

To determine the scaling of $C_d$,  we use the trace and norm identities from Appendix \ref{AppHaarbound}, which for $\ell=L$ give
\[
\frac{R^2}{L^2}=1+\left(\frac aL\right)^2+
\frac{(1+a/L)^2}{d-2}.
\]
Since $R/L\to1$, this implies $a/L\to0$. Consequently,  using the expression of $b$ in \eqref{eq:coefficient}:
\[
\frac{(L-a)(L-b)^{d-2}}{L^{d-1}}
=\left(1-\frac aL\right)
\left(1+\frac{1+a/L}{d-2}\right)^{d-2}\longrightarrow e.
\]
Together with $K\to e/2$ and $((d-1)/d)^{d-1}\to e^{-1}$,
this proves $C_d\to2/e$.
Finally,  from $H_d=\log d+O(1)$ and $-\log(1-x)=x+O(x^2)$, we get
\begin{equation}
\log(m)\ge\log\!\left\{C_d\left[1-\frac{v(d-1)}{(d+1)(H_d-1)}\right]^{-(d-1)}\right\}
=(v+o(1))\frac d{\log d}.
\end{equation}

\section{Finite-setting analysis}\label{AppG}
In this section we expand the finite analysis introduced in the main text.  We consider a scenario in which Alice receives a set of $N$ Haar-random pure states $x_i\in\mathbb C^d$, and Bob receives an independent set of $N$ Haar-random orthonormal bases $y_i=(y_{i,1},\ldots,y_{i,d})$. His output is $b_i\in\{1,\ldots,d,\varnothing\}$, with $\varnothing$ denoting no detection. The witness and detection probability in the ideal $N\to \infty$ case are
\[
S=\int dx\, dy\, \sum_{b=1}^d \left(\left|\braket{x}{y_b}\right|^2-\frac{1}{d}\right) p(b|x,y),
 \qquad P=\int dx\, dy\, p(b\ne\varnothing| x, y).
\]
We also consider the upper classical bound and follow the notation from Result \ref{result3_appendix}:
\begin{equation}
 S_C\le\alpha P_C+\beta+m\kappa_d(\alpha,\beta),\qquad
 \kappa_d(\alpha,\beta)=\sup_{0\le q\le1}U(q;\alpha q+\beta),
 \quad\alpha,\beta\ge0.
 \label{eq:D}
\end{equation}
In each of the trials, we sample a fresh independent pair $(x_i,y_i)$ from a private list generated in advance and record Bob's output. We keep every trial,  including no detection.  For \emph{fair sampling}, we use the lossless model $P=1$,  set $\alpha=0$ and replace $\kappa_d(\alpha,\beta)$ by $U(1;\beta)$.

\subsection{A finite-trial test and its proof}\label{AppFinite:test}
Before collecting the certification data, fix the parameters $\alpha,\beta$ (hence $\kappa_d(\alpha,\beta)$) and take an extra parameter $\gamma$, whose range will be set later on.   Define the single-trial score
\begin{equation}
 X_i=\mathbf1_{b_i\ne\varnothing}
 \left(\abs{\braket{x_i}{y_{i,b_i}}}^2-\frac1d-\alpha\right),
 \label{eq:score}
\end{equation}
with $X_i\ge-1/d-\alpha$ and $X_i=0$ for events with no detection.  Let us assume we are collecting the data associated with trial $i$, and let us denote by $\mathcal{F}_{i-1}$ the variable taking into account all events up to trial $i-1$, i.e.  all past events.  Then,  the classical mean of $X_i$ conditional to any past history $\mathcal{F}_{i-1}=h$  is at most $\beta+m\kappa_d$ by Eq~\eqref{eq:D} :
\begin{equation}
\begin{aligned}\label{eq:cond_test}
\E_C[X_i\mid \mathcal{F}_{i-1}=h]&=\int dx_i\, dy_i\, \sum_{b=1}^d \left(\abs{\braket{x_i}{y_{i,b}}}^2-\frac1d-\alpha\right) p_C(b| x_i, y_i, h)\\
&=S_{C,i}-\alpha P_{C,i}\le\beta+m\kappa_d.
\end{aligned}
\end{equation}
Since at every trial the inputs are independently Haar-distributed and independent of all previous history,  the conditional strategy is again an admissible classical $m$-message protocol.  Therefore, Result \ref{result3_appendix} applies and the bound is valid.  Now,  let us define the $\gamma$-dependent figure of merit $E_N$ which will take into account the accumulative evidence due to $X_i$ after $N$ trials:
\[
E_N(m)=\prod_{i=1}^N
 \frac{1+\gamma X_i}{1+\gamma(\beta+m\kappa_d)}.
\]
The range of $\gamma$ is taken such that $E_N>0$ for any number of trials. To this end, we constraint it so that $0<\gamma<(\alpha+1/d)^{-1}$. It leads us to the following result.
\begin{proposition}
For every classical $m$-message model satisfying the protocol assumptions and any value $0<\varepsilon<1$, 
\begin{equation}
 E_N(m)=\prod_{i=1}^N
 \frac{1+\gamma X_i}{1+\gamma(\beta+m\kappa_d)}
 \quad\text{satisfies}\quad
 \Pr_C\!\left(E_N(m)\ge\frac1\varepsilon\right)\le\varepsilon.
 \label{eq:test}
\end{equation}
Here,  assuming that the data $\{X_i\}_i$ is collected under the classical model hypothesis, $\varepsilon$ is a parameter quantifying the trade-off between how much the classical bound $\E_C[E_N(m)]\le1$ is violated and how likely it is for this violation to take place. Thus,  the choice $\varepsilon=E_N(m)^{-1}$ gives a valid $p$-value whenever it is lower than one.
\end{proposition}
\begin{proof}
Each factor in $E_N(m)$ is positive and has conditional expectation at most one. Indeed,  conditioned to the previous history,  applying Eq~\eqref{eq:cond_test} we have
\[\begin{gathered}
\E_C\left[E_N\mid \mathcal{F}_{N-1}\right]=E_{N-1}\E_C\left[\frac{1+\gamma X_N}{1+\gamma(\beta+m\kappa_d)}\mid \mathcal{F}_{N-1}\right]\le E_{N-1}\\ 
\implies \E_C\left[E_N\right]\leq\E_C\left[E_{N-1}\right]\le\cdots\le\E_C\left[E_{1}\right]\le1.
\end{gathered}
\]
In the first step we could remove the $N-1$ factor because the expected value is subject to a fixed previous history.  The chain of inequalities follows from applying the expectation value with respect to the previous history and from iteratively repeating the argument. Consequently, for any number of trials the expected value is upper-bounded by one.  Applying then Markov's inequality directly proves Eq~\eqref{eq:test}. 
\end{proof}

Finally, consider a set of observed data $\{X_i\}_i$ and fix a significance level $\varepsilon$.  By solving the condition $E_N(m)\geq1/\varepsilon$ in \eqref{eq:test},  we conclude that we can exclude every positive integer $m<m_N$, where
\begin{equation}
m_N=\frac1{\kappa_d\gamma}
 \left[ \exp\!\left(\frac1N\sum_i\log(1+\gamma X_i)+\frac{\log\varepsilon}{N}\right)-1 -\gamma\beta\right].
 \label{eq:observed}
\end{equation}

\subsection{Expected certification under the quantum model}\label{AppFinite:quantum}
We now compute the expected certification when assuming the quantum model detailed in the main text. The idea is to obtain an expression of the certified alphabet size by using the probability of getting a violation under the quantum model.  In addition to certify the violation at a certain $p$-value $\varepsilon$, we will also demand the certification to be at a $1-\delta$ statistical level, with $\delta=0.05$.  By definition and assuming the data $\{X_i\}_i$ is collected under the quantum model,  this is equivalent to require the probability of obtaining a violation for a $p$-value $\varepsilon$ to be of at least $1-\delta=95\%$:
\[
\Pr_Q\!\left(E_N(m)\ge\frac1\varepsilon\right)\ge 1-\delta\iff \Pr_Q\!\left(E_N(m)<\frac1\varepsilon\right)\le\delta, \quad \text{with} \quad \delta=0.05.
\]
Since both $E_N$ and $\varepsilon$ are positive, the inequality in the right-most probability reverses when applying any negative power $-r<0$ at both sides:
\[
\Pr_Q\!\left(E_N(m)<\frac1\varepsilon\right)=\Pr_Q\!\left(E_N(m)^{-r}>\frac1{\varepsilon^{-r}}\right)=\Pr_Q\!\left(E_N(m)^{-r}>\varepsilon^{r}\right).
\]
Therefore, we introduce this extra positive parameter $r$ which we can be optimized.  Assuming i.i.d.  trials and applying Markov's inequality gives
\begin{equation} \label{eq:power}
\Pr_Q\!\left(E_N(m)^{-r}>\varepsilon^{r}\right)
\le
\varepsilon^{-r}\mathbb E_Q[E_N(m)^{-r}]=\varepsilon^{-r}
 \left[1+\gamma(\beta+m\kappa_d)\right]^{Nr} \E_Q\left[(1+\gamma X)^{-r}\right]^N,
\end{equation}
where in the last step we have used the definition of $E_N$ in \eqref{eq:test}.  Let us assume for the moment that we are able to compute $M_{-r}\equiv\E_Q\left[(1+\gamma X)^{-r}\right]$.  In order to get the desired $95\%$ power, we just need to impose the right-hand side of \eqref{eq:power} to be lower or equal to $\delta$. Hence,  solving the condition for $m$ gives an explicit threshold $m_N$:
\begin{equation}
 \varepsilon^{-r}
 \left[1+\gamma(\beta+m\kappa_d)\right]^{Nr}\left[M_{-r}\right]^N\le\delta \implies
 m\le m_N=\frac{1}{\kappa_d(\alpha,\beta)\gamma}\left[\delta^{1/(rN)} \varepsilon^{1/N}\left[M_{-r}\right]^{-1/r}-1-\gamma\beta\right].
 \label{eq:finite}
\end{equation}
This implies that every positive integer $m<m_N$ can be excluded at significance $\varepsilon$ with power at least $1-\delta$.  It is left then to compute $M_{-r}$ for the quantum model we have considered in the main text. This is,  we subject Alice’s
state to isotropic noise, namely $\rho_x = v \ketbra{x}+\frac{1-v}{d}\id$, where $v\in[0,1]$ is the visibility.  Furthermore, we account for losses by Bob’s measurements having an efficiency $\eta\in[0,1]$, rendering his POVMs to be $M_{b|y}=\eta \ketbra{y_b}$ and $M_{\varnothing|y}=(1-\eta)\id$. The resulting noisy and lossy quantum correlations become
\begin{equation}
 p_Q(b|x,y)=\eta\left[v\abs{\braket{x}{y_b}}^2+\frac{1-v}{d}\right],
 \qquad p_Q(\varnothing| x,y)=1-\eta.
 \label{eq:quantum}
\end{equation}
Then, $P_Q=\eta$ and $S_Q=\eta v(d-1)/[d(d+1)]$.  Notice that we can split the expected value we want to compute as
\[
\begin{aligned}
M_{-r}=\E_Q\left[(1+\gamma X)^{-r}\right]&=\eta\E_Q\left[(1+\gamma X)^{-r}\mid \text{click}\right]+(1-\eta)\E_Q\left[(1+\gamma X)^{-r}\mid \text{no click}\right]\\
&=\eta\E_Q\left[(1+\gamma X)^{-r}\mid \text{click}\right]+(1-\eta),
\end{aligned}
\]
where we have used that the probability of detecting a click is $P_Q=\eta$, and that by definition of $X$ the expected value given that there is no click is exactly one for any $r$: $\E_Q\left[(1+\gamma X)^{-r}\mid \text{no click}\right]=1$.  To compute the first term,  we directly integrate the density function $f(z)$ of getting a squared overlap $z=\abs{\braket{x}{y_b}}^2$ conditional to a detection :
\[
\E_Q\left[(1+\gamma X)^{-r}\mid \text{click}\right]=\int {\rm d}z\,[1+\gamma(z-1/d-\alpha)]^{-r} f(z).
\]
The function $f(z)$ can be obtained from the law of total probability conditioned on a detection and the fact that, by Haar invariance, each squared overlap $z$ has the same density $f_{z_b}(z)=(d-1)(1-z)^{d-2}$. For instance,  from \eqref{eq:quantum}:
\[
f(z)=\frac{1}{\eta}\sum_{b=1}^d  p_Q(b\mid z) f_{z_b}(z)=(d-1)(1-z)^{d-2}(d\,v\,z+ 1-v).
\]
Finally,
\begin{equation} \label{eq:moment}
 M_{-r}=\eta(d-1)\int_0^1{\rm d}z\,
 \frac{(1-z)^{d-2}(v d z+1-v)}{[1+\gamma(z-1/d-\alpha)]^r} +(1-\eta).
\end{equation}
Replacing \eqref{eq:moment} in \eqref{eq:finite} gives the final result.  The expression of $m_N$ in \eqref{eq:finite} applies for any set of values $(\alpha, \beta,\gamma, r)$.  Under fair sampling, we use $\eta=1$, then $\alpha=0$ is optimal (as explained in Appendix \ref{AppSimplifiedHaar}) and $\kappa_d=U(1;\beta)$.  In particular,  the optimal $\beta$ parameter can also be computed since the only $\beta$-dependence in $\kappa_d$ comes from $U(1;\beta)\propto(\ell(1)-\beta)_+^d$. Therefore,  calling $B_N=(\delta^{1/(rN)} \varepsilon^{1/N}\left[M_{-r}(\alpha=0)\right]^{-1/r}-1)/\gamma$, we get that the optimal $\beta$ at fixed $B_N\in(0,\ell(1))$ is
$\beta=(dB_N-\ell(1))_+/(d-1)$, where $\ell(1)$ is given in Result \ref{result3_appendix}. This follows by differentiating $(B_N-\beta)/[\ell(1)-\beta]^d$.

\subsection{Exponential separation with finite statistics}\label{App_finitestat_expsep}
Let us prove the following relation
\begin{equation}\label{eq:App_m_comparison}
m_{\infty}(d,v_{\mathrm{eff}},\eta)
\leq m_N(d,v,\eta)
\leq m_{\infty}(d,v,\eta),
\end{equation}
where $m_\infty$ is the supremum over $\alpha,\beta$ of $(S_Q-\alpha\eta-\beta)/\kappa_d$.  The upper bound is direct since increasing the number of trials at least improves the certified alphabet. However and for completeness, we present a short proof based on Jensen's inequality over $M_{-r}^{-1/r}$:
\begin{equation}\label{eq:upp_bound_m}
\begin{aligned}
M_{-r}^{-1/r}=\E_Q\left[(1+\gamma X)^{-r}\right]^{-1/r}\leq 1+\gamma \E_Q\left[X\right]=1+\gamma \left(S_Q-\alpha\eta\right)\\
\implies m_N\le \frac{1}{\kappa_d(\alpha,\beta) \gamma}\left[M_{-r}^{-1/r}-1-\gamma\beta\right]\le\frac{S_Q-\alpha\eta-\beta}{\kappa_d(\alpha,\beta)}=m_\infty.
\end{aligned}
\end{equation}
where in the last step of the first chain we directly used the definition of $X$ in \eqref{eq:score}, while for the first inequality on $m_N$ we used $\varepsilon,\delta\le1$.
For the lower bound,  we consider only the regime for which $\alpha\eta\le S_Q$, since otherwise $m_\infty\le0.$ Hence from the value of $S_Q$ we get $\alpha\le (d-1)/(d(d+1))\le1/d$ so $X\ge-2/d$.  Besides, using the explicit expression of the density $f(z)$ above,
\[
\begin{aligned}
\E_Q[(dX)^2]&=\eta\E_Q[(dX)^2\mid \text{click}]=\eta\int_0^1{\rm d}z\,(dz-1-d\alpha)^2f(z)=\eta\int_0^1{\rm d}z\,(dz-1)^2f(z)
-d^2\alpha(2S_Q-\eta\alpha)\\
&\le\eta\int_0^1 {\rm d}z\,(d\,z-1)^2 f(z)
=\eta\frac{d-1}{d+1}\left(1+2v\frac{d-2}{d+2}\right)\le\eta(1+2v)\implies \E_Q[X^2]\le\frac{\eta(1+2v)}{d^2}.
\end{aligned}
\]
Let us take $r=1$ and define $x=\log(1/(\varepsilon\delta))$.  We now bound the expression of $\delta^{1/N} \varepsilon^{1/N}\left[M_{-1}\right]^{-1}=e^{-x/N}M_{-1}^{-1}$ in \eqref{eq:finite}.  To this end, we notice the following chain of inequalities 
\begin{equation}\label{eq:bound_M}
\begin{aligned}
\delta^{1/N} \varepsilon^{1/N}\left[M_{-1}\right]^{-1}-1=\frac{e^{-x/N}}{M_{-1}}-1=e^{-x/N-\log M_{-1}}-1
\ge -\log M_{-1}-\frac{x}{N}\ge 1-M_{-1}-\frac{x}{N}
\\
=\gamma\E_Q[X]-\gamma^2\E_Q\!\left[\frac{X^2}{1+\gamma X}\right]-\frac{x}{N}
\ge \gamma(S_Q-\alpha\eta)-\eta\left[\frac{\gamma^2(1+2v)}{d^2-2d\gamma}+\frac{x}{\eta\,N}\right],
\end{aligned}
\end{equation}
where the first inequality follows from $e^u\ge 1+u$, while the second from $\log u\le u-1$.  To go from the first to second line we have used the identity $1/(1+u)=1-u+u^2/(1+u)$.  In the last inequality we have used both the upper bound over $\E_Q[X^2]$ and $X\ge-2/d$.  Notice that this inequality applies for choices $0<\gamma\d/2$, which is indeed the case as we will see later on. Substituting the bound \eqref{eq:bound_M} in \eqref{eq:finite}:
\begin{equation}\label{eq:low_bound_m}
m_N \geq\frac{1}{\kappa_d\gamma}\left[\gamma(S_Q-\alpha\eta)-\eta\left(\frac{\gamma^2(1+2v)}{d^2-2d\gamma}+\frac{x}{\eta\,N}\right)-\gamma\beta\right] =\frac{1}{\kappa_d}\left[S_Q-\alpha\eta-\beta-\frac{\eta}{d}\left(\frac{\gamma(1+2v)}{d-2\gamma}+\frac{dx}{\gamma\eta N}\right)\right].
\end{equation}
We can maximize the right-most expression as a function of $\gamma$, which gives the optimal value $\gamma=d(2+\sqrt{\eta
N(1+2v)/x})^{-1}\le d/2\le(\alpha+1/d)^{-1}$.  Evaluating \eqref{eq:low_bound_m} for this value yields
\begin{equation}
m_N\ge\frac{S_Q-\eta\Delta_N/d-\alpha\eta-\beta}{\kappa_d},
\qquad \Delta_N=2\sqrt{\frac{(1+2v)\log(1/(\varepsilon\delta))}{\eta\,N}}+\frac{2\log(1/(\varepsilon\delta))}{\eta\,N}.
\end{equation}
By Eq~\eqref{Qprotocol}, subtracting $\eta\Delta_N/d$ from $S_Q$ amounts to replacing $v$ by $v_{\mathrm{eff}}=v-\frac{d+1}{d-1}\Delta_N$. Optimising over $\alpha,\beta$ thus proves \eqref{eq:m_comparison} for $v_{\mathrm{eff}}>0$. For fixed $v,\eta>0$, we can choose $N$ independently of $d$ such that $\Delta_N=\chi\,v$ for any fraction $0<\chi<1$ we want.  Applying Eq~\eqref{boundanaltic} and \eqref{eq:m_asymp_log} at $v_{\mathrm{eff}}$ then gives
\[
\log m_N\ge\left(\frac{(1-\chi)v}{2}-o(1)\right)\frac{d}{\log d},
\]
so the exponential separation persists at fixed $N$.

\section{A single detector suffices}\label{AppSingleDetector}
We show that our proposal can be adapted to experiments in which Bob performs only binary measurements, corresponding to projections onto individual pure states. This considerably simplifies the experimental implementation since it dispenses with the need for complete outcome detection. We will see that the simpler classical bound of Appendix~\ref{AppSimpleBound} retains its full tolerance to noise and loss, at the expense of an increased number of experimental trials.

\textit{Quantum protocol.---}
Alice and Bob receive independent Haar-random unit vectors $x,y\in\mathbb C^d$. Alice prepares the state $\rho_x=v\ketbra{x}+(1-v)\id/d$ and Bob performs the binary measurement
\begin{equation}
M_{1|y}=\eta\ketbra{y},\qquad
M_{\varnothing|y}=\id-\eta\ketbra{y},
\end{equation}
where $b=1$ denotes a detection and $b=\varnothing$ denotes the absence of a detection. We consider the modified witness and detection probability
\begin{equation}\label{eq:single_SP}
S^{(1)}=\int dx\,dy\,\left(\abs{\braket{x}{y}}^2-\frac1d\right)p(1|x,y),
\qquad
P^{(1)}=\int dx\,dy\,p(1|x,y).
\end{equation}
Since $p_Q(1|x,y)=\eta[v\abs{\braket{x}{y}}^2+(1-v)/d]$, using the first two Haar moments of the squared overlap gives
\begin{equation}\label{eq:single_quantum}
S_Q^{(1)}=\eta v\frac{d-1}{d^2(d+1)},
\qquad
P_Q^{(1)}=\frac{\eta}{d}.
\end{equation}
Thus, both quantities are reduced by a factor $d$ compared with Eq~\eqref{Qprotocol}. Notice that even for unit detection efficiency, the probability of a detection is only $1/d$. All trials, including those in which the detector does not click, are retained in the analysis.

\textit{Classical bound.---}
We follow the proof of Result~\ref{ResultSimple} in Appendix~\ref{AppSimpleBound}. For a fixed value of the shared randomness $\lambda$ and a message $c$, define
\begin{equation}
f_c(x)=p_A(c|x,\lambda),\qquad
g_c(y)=p_B(1|y,\lambda,c),\qquad
a_c=\int dx\,f_c(x),\qquad
b_c=\int dy\,g_c(y).
\end{equation}
Using the notation of Appendix~\ref{AppSimpleBound}, we obtain
\begin{equation}
P_\lambda^{(1)}=\sum_c a_cb_c,\qquad
S_\lambda^{(1)}=\sum_c\Tr(T_{f_c}T_{g_c})
\leq\frac1{ds}\sum_c a_cb_c
\left[1-\left(\frac{a_c}{K}\right)^s\right]
\left[1-\left(\frac{b_c}{K}\right)^s\right],
\end{equation}
where the inequality follows from Cauchy--Schwarz and Eq~\eqref{eq:C-norm}, with $s=1/(d-1)$ and $K=(1+1/d)^d/2$. Importantly, although we now only have $b_c\leq1$ instead of $b_c\leq1/d$, the auxiliary inequality~\eqref{eq:C-support} holds over the entire interval $0\leq a_c,b_c\leq1$. Applying it termwise, using $\sum_c a_c=1$ and averaging over the shared randomness yields
\begin{equation}\label{eq:single_affine}
S_C^{(1)}\leq\frac1{ds}\left[uP_C^{(1)}+j+mk\right],
\end{equation}
where $u,j,k$ are defined as in Appendix~\ref{AppSimpleBound}. Comparing with Eq~\eqref{eq:affine}, we see that $dS_C^{(1)}$ and $dP_C^{(1)}$ satisfy precisely the same family of affine inequalities as $S_C$ and $P_C$ in the original protocol.

Explicitly, writing $P=P_C^{(1)}$, for $m\geq2$ and $0<P\leq1/d$, choosing $a_0=1/m$ and $b_0=P$ when $m\geq1/P$, and $a_0=b_0=\sqrt{P/m}$ otherwise, gives
\begin{equation}\label{eq:single_classical}
S_C^{(1)}\leq\frac{P}{ds}
\begin{cases}
\displaystyle
\left[1-\left(\frac{P}{K^2m}\right)^{s/2}\right]^2,
&m\leq1/P,\\[8pt]
\displaystyle
\left[1-\left(\frac1{Km}\right)^s\right]
\left[1-\left(\frac{P}{K}\right)^s\right],
&m\geq1/P.
\end{cases}
\end{equation}
Since the quantum values in Eq~\eqref{eq:single_quantum} are also reduced by a factor $d$, the resulting certification of the classical alphabet size is identical to that obtained from Result~\ref{ResultSimple} for complete outcome detection, for every $d$, $v$ and $\eta$. In particular, for $m\geq d/\eta$, a classical alphabet of size $m$ is excluded whenever
\begin{equation}\label{eq:single_visibility}
v>(d+1)\left[1-\left(\frac1{Km}\right)^{\frac1{d-1}}\right]
\left[1-\left(\frac{\eta}{Kd}\right)^{\frac1{d-1}}\right].
\end{equation}
Moreover, for fixed $v,\eta>0$, Eq~\eqref{eq:single_visibility} implies that any classical simulation must satisfy
\begin{equation}
\log m\geq\left(v-o(1)\right)\frac{d}{\log d},
\end{equation}
thereby establishing an exponential separation between classical and quantum communication also for binary measurements.

\textit{Finite statistics.---}
The statistical test in Appendix~\ref{AppG} applies directly to the affine bound~\eqref{eq:single_affine}. Specifically, for parameters $0<a_0\leq b_0\leq1/2$ fixed before the experiment, we identify
\begin{equation}
\alpha=\frac{u}{ds},\qquad
\beta=\frac{j}{ds},\qquad
\kappa_d^{(1)}=\frac{k}{ds},
\end{equation}
and associate to each trial the score
\begin{equation}
X_i=\mathbf1_{b_i=1}
\left(\abs{\braket{x_i}{y_i}}^2-\frac1d-\alpha\right).
\end{equation}
Consequently, Result~\ref{ResultStats} holds with $\kappa_d$ replaced by $\kappa_d^{(1)}$, including when the classical devices have memory between trials.

To evaluate the statistical power, notice that the probability density of the squared overlap $z=\abs{\braket{x}{y}}^2$ conditioned on a detection is
\begin{equation}
f(z)=\frac{p_Q(1|z)}{P_Q^{(1)}}(d-1)(1-z)^{d-2}
=(d-1)(1-z)^{d-2}(dvz+1-v).
\end{equation}
This is  the same density as in Appendix~\ref{AppFinite:quantum}. The only change in the distribution of the score is therefore that the detection probability decreases from $\eta$ to $\eta/d$. Hence, the calculation in Appendix~\ref{App_finitestat_expsep} carries over with this substitution. In particular, at significance level $\varepsilon$ and statistical power of at least $1-\delta$, the finite-statistics correction to the visibility becomes
\begin{equation}
v_{\mathrm{eff}}=v-\frac{d+1}{d-1}\Delta_N^{(1)},\qquad
\Delta_N^{(1)}
=2\sqrt{\frac{d(1+2v)\log(1/(\varepsilon\delta))}{\eta N}}
+\frac{2d\log(1/(\varepsilon\delta))}{\eta N}.
\end{equation}
In other words, any alphabet excluded by Eq~\eqref{eq:single_classical} at visibility $v_{\mathrm{eff}}>0$ can be excluded with the stated significance and statistical power at visibility $v$, using the corresponding parameters of the affine bound. Since $\Delta_{dN}^{(1)}=\Delta_N$, the same finite-statistics correction as for complete outcome detection is obtained by increasing the number of trials by a factor $d$. No fair-sampling assumption is required.

\end{document}